\RequirePackage{fix-cm}
\documentclass{pasj02}
\ifdefined\pdfminorversion\pdfminorversion=7\relax\fi
\usepackage{amsmath,array,booktabs,graphicx,xcolor}
\usepackage{url}
\jyear{2026}
\Received{}
\Accepted{}

\begin{document}
\title{Identifying technosignature lifetime distributions with \mbox{repeated} radio SETI observations}
\author{Hayato \textsc{Shimabukuro}\altaffilmark{1,2,3}\altemailmark \email{shimabukuro@ynu.edu.cn}}
\altaffiltext{1}{South-Western Institute for Astronomy Research (SWIFAR), Yunnan University, Kunming, Yunnan 650500, People's Republic of China}
\altaffiltext{2}{Key Laboratory of Survey Science of Yunnan Province, Yunnan University, Kunming, Yunnan 650500, People's Republic of China}
\altaffiltext{3}{Graduate School of Science, Division of Particle and Astrophysical Science, Nagoya University, Chikusa-ku, Nagoya 464-8602, Japan}
\maketitle

\begin{abstract}
A radio technosignature can disappear temporarily or permanently between visits. Under stationary Poisson formation and complete recovery, a population with two-state Markov emission independent of window lifetime has an always-emitting counterpart with a different lifetime distribution. The two populations give the same snapshot and two-epoch count distributions at every lag. For windows detected at both endpoints of a three-visit sequence, the survival factor cancels from the fraction also detected at the middle visit. With calibrated recovery, this fraction at several spacings constrains intermittency independently of lifetime. The Breakthrough Listen Green Bank Telescope (GBT) L-band survey of 882 targets gives a 95\% upper limit of 2.67\% on the prevalence of persistent transmitters at an adopted recovery efficiency of 0.127. For long-lived transmitters with an ON fraction of 0.30 and a ten-minute emission correlation time, the limit is 25.4\% at nominal scan starts and 28.7\% using measured starts for 996 of 1013 cadences and nominal starts for the rest. With the latter schedule, requiring continuous emission throughout each of the three five-minute on-source scans raises the limit to 49.9\%. We simulated Weibull lifetimes ($k=2$, mean 365 days) with 0.24 windows per target. Identification required a posterior probability of at least 0.9 for the generating law. With complete recovery and 96,960 target-epoch measurements, three-epoch histories identified the law in 82.2\% of surveys under the baseline prior, compared with 17.5\% for two-epoch histories at matched separations. A wider prior reduced the three-epoch fraction to 79.5\%. At the GBT limit for initially present windows, the three-epoch success rate exceeded 80\% under both priors at about $4.86\times10^5$ measurements. Surveys should retain histories with a missed middle visit.
\end{abstract}


\section{Introduction}\label{sec:intro}

In a radio search for extraterrestrial intelligence (SETI), a source which is capable of transmitting at two visits may emit toward Earth during only one of them. The detection pattern is governed by two timescales. One is the lifetime of the activity that makes transmission possible, and the other is the emission correlation time, which describes how long the ON or OFF state at one visit helps to predict the state at a later visit. Both timescales affect the chance of detecting no signals and the chance of detecting the same source more than once. In this paper, we address the question of whether repeated observations can tell these two timescales apart. Note that other technosignatures, such as engineered atmospheric constituents, waste heat, and artificial structures, probe the lifetimes of different forms of technological activity \citep{Tarter2007,Wright2018,Wright2022}.

The Drake equation \citep{Drake1965,Tarter2001} gives the expected number $N$ of communicating civilizations in the Milky Way as
\begin{equation}
N = R_\star f_p n_e f_l f_i f_c L.
\end{equation}
Here, $R_\star$ is the star formation rate, $f_p$ is the fraction of stars with planets, and $n_e$ is the mean number of planets that could support life per planetary system. Furthermore, $f_l$ is the fraction of such planets on which life develops, $f_i$ is the fraction of planets with life on which intelligent life develops, and $f_c$ is the fraction of planets with intelligent life which host civilizations capable of transmitting detectable signals. The first six factors together give the rate at which such civilizations emerge, while the remaining factor, $L$, is the mean duration of their communicative phase.

However, the period during which a particular radio signal is detectable can differ from the lifetime of the civilization that produced it. For example, it may span only a small fraction of that lifetime \citep{Garrett2026}, and an autonomous transmitter can continue emitting even after the civilization that built it has disappeared \citep{Wright2022}. Hereafter, we refer to the period in which a source can produce a particular radio signal as the ``activity window'', and its duration is denoted by $T$. A source may switch off temporarily during the window, but we regard the window as ended only when the source can no longer produce that signal.

So far, lifetime distributions have been introduced into models of communicating civilizations in the Milky Way from two points of view. The first point of view is {\it uncertainty in the factors of the Drake equation}. Sandberg, Drexler, and Ord (\yearcite{SandbergDrexlerOrd2018}) assigned a probability distribution to each factor including $L$, and showed how the resulting uncertainty in the number of civilizations affects the interpretation of the Fermi paradox. \citet{Maccone2010} also regarded the factors as random variables, and a lognormal distribution was derived for the number of civilizations.

The second point of view is {\it differences in the duration of the communicative phase among civilizations}. For example, in the model of Glade, Ballet, and Bastien (\yearcite{Glade2012}), civilizations appear in a Poisson process and each lifetime is drawn independently from a general distribution. Then, the number of civilizations which are still communicating at a given time also obeys a Poisson distribution whose mean depends on the integral of the survival function. If the emergence rate is constant and the mean lifetime is finite, the mean of this count approaches the product of the rate and the mean lifetime. \citet{Kipping2021} considered the case of exponential lifetimes in a stationary birth--death model. \citet{Tsumura2026Lifetime} examined how communicative lifetimes and detection ranges jointly affect the number of civilizations detectable at a given epoch and the connectivity of Galactic communication networks. In this work, we allow the activity-window duration $T$ to vary among radio sources in the same way.

We should also note that a survey is more likely to observe a long-lived signal because such a signal reaches Earth over a longer interval. Balbi and {\v C}irkovi{\'c} (\yearcite{BalbiCirkovic2021}) performed Monte Carlo simulations of Galactic technosignatures, and they found that a small fraction of long-lived signals could account for most of the signals observable from Earth even when most signals were short-lived at birth. In their simulations, separate lifetimes were assigned to civilizations and their technosignatures, and Weibull distributions were used so that the termination rate can change with age.

A related bias toward older civilizations was also found by Kipping, Frank, and Scharf (\yearcite{KippingFrankScharf2020}) in a Bayesian model of first contact. In the case of a radio survey, the lifetime of the first detected signal also depends on the relative numbers of short- and long-lived signals. Balbi and Grimaldi (\yearcite{BalbiGrimaldi2024}) assumed power-law lifetime distributions motivated by Lindy's law, and according to their result, the most likely first detection is a relatively short-lived signal if such signals sufficiently outnumber the long-lived ones. The sampling of civilizations and their transmissions by a survey was described with point processes by \citet{Lacki2024}.

Under stationary Poisson formation and independent lifetimes, the distribution of counts in a complete snapshot is the same for all lifetime laws as long as they have the same mean and formation rate. However, once we have two complete snapshots, we can use the covariance of the counts, which measures the mean number of windows present at both epochs. The same problem is known as an infinite-server queue, where the arrival time of a customer and the time spent in service play the roles of the birth time and the duration of a window, respectively \citep{EickMasseyWhitt1993}. For this queue, \citet{Goldenshluger2016} investigated how to infer the service-time distribution from a time series of customer counts.

The situation is more complicated in a radio survey, because a repeat is missed not only due to termination but also due to a temporary OFF state or incomplete recovery. Thus, we connect the population covariance to associated detections of the same activity window by taking into account correlated emission and joint recovery. In this paper, we determine what repeated observations can measure about the lifetime distribution, and we show that the answer depends on whether a source is visited twice or three times.

Intermittency and extended observing windows have long informed SETI search design \citep{Gray2020}, together with multidimensional and spatio-temporal search frameworks \citep{Wright2018,Sheikh2020,Davenport2019}. In particular, the nearby-star program of Breakthrough Listen (BL), which is a large-scale radio and optical search, provides an observing schedule suitable for examining these effects. In its sensitive narrowband searches with the Green Bank Telescope (GBT) and Parkes \citep{Enriquez2017,Price2020}, repeated ON-source scans are alternated with OFF-source reference fields in order to reject radio-frequency interference (RFI), and some targets are revisited after much longer intervals. As a result, these sequences select signals by their temporal behavior as well as by sensitivity, frequency, and drift rate. Note that the prevalence limits from these surveys refer to transmitters with high duty cycles \citep{GarrettSiemion2023,Mason2026}.

Temporal sampling is also important for larger surveys. For example, the Breakthrough Listen user-supplied equipment (BLUSE) system on MeerKAT runs an autonomous commensal survey alongside the primary science program of the telescope \citep{Czech2026}. Since it has processed more than 1.2 million coherent-beam pointings including repeats, the survey accumulates revisits as well as new targets. \citet{Uno2027MeerKATClusters} used the MeerKAT commensal system to search 18 galaxy clusters for narrowband technosignatures. The same consideration applies to SKA searches, in which high temporal and spectral resolution products and multiple observing modes are planned \citep{Tremblay2026}.

Under stationary Poisson formation and complete recovery, an always-emitting population with a different lifetime distribution reproduces the snapshot and two-epoch count distributions of a population with two-state Markov emission independent of window lifetime at every lag (Section~\ref{sec:twoclocks}). For windows detected at both endpoints, the fraction also seen on a middle visit constrains intermittency independently of the lifetime distribution when measured at several spacings with calibrated recovery (Section~\ref{sec:three-epoch-identity}). The same conditioning is used in capture--recapture studies in ecology. For the GBT L-band null result, the 95\% prevalence limit of 2.67\% for persistent transmitters becomes 25.4\% for point sampling at nominal scan starts, assuming an ON fraction of 0.30 and a ten-minute correlation time, with a minimum of 8.29\% near 1.5 days (Section~\ref{sec:price}). In simulations with complete recovery and the baseline prior, three-epoch histories identify the long-lived Weibull $k=2$ law in 82.2\% of surveys, compared with 17.5\% for two-epoch histories at the same separations and observing cost (Section~\ref{sec:three-epoch}).

This paper is organized as follows. In Section~\ref{sec:model}, we describe the survival model and the lifetime information contained in a single snapshot. In Section~\ref{sec:temporal}, we consider repeated observations and show what two and three epochs can measure. In Section~\ref{sec:price}, we apply the model to the GBT L-band null result. In Section~\ref{sec:ident}, we examine the lifetime inference with simulated repeat detections. Finally, we discuss our results in Section~\ref{sec:discussion} and summarize them in Section~\ref{sec:conclusions}.

\section{The lifetime information in a snapshot}\label{sec:model}

\subsection{From a lifetime factor to a survival process}

Let $T$ be the total duration of an activity window and $a$ be the time elapsed since it began, so that the window is still open if $T>a$. As mentioned in Section~\ref{sec:intro}, the activity window for a narrowband signal ends when the source permanently loses the ability to emit it. Thus, if the source can resume transmission after a pause, we regard that pause as a part of the same window.

The survival function and its mean are given by

\begin{equation}
 S(a)=P(T>a),\qquad
 \mu\equiv\mathrm{E}[T]
 =\int_0^\infty S(a)\,da.
 \label{eq:survival}
\end{equation}

Here, the survival function $S(a)$ gives the fraction of newly formed windows that last longer than $a$. We assume that activity windows begin according to a nonhomogeneous Poisson process with rate $\Gamma(t)$. This means that the numbers of windows that begin in disjoint time intervals are independent, and that the expected number of new windows in an infinitesimal interval of length $dt$ near time $t$ is $\Gamma(t)\,dt$. We also assume that all lifetimes follow the same distribution and are independent of one another and of the start times.

Let $B(t_1,t_2)$ be the number of new activity windows that begin between
$t_1$ and $t_2$. Since its mean is the integral of the formation rate over that interval, its distribution is given by
\begin{equation}
 B(t_1,t_2)
 \sim
 {\rm Poisson}\!\left[
 \int_{t_1}^{t_2}\Gamma(t)\,dt
 \right].
 \label{eq:formation_poisson}
\end{equation}
Here, $\operatorname{Poisson}(m)$ denotes the count distribution with mean
$m$ and probability $e^{-m}m^k/k!$ for $k=0,1,2,\ldots$ events. In order to separate the overall rate scale from the time dependence, we write the formation rate as
\begin{equation}
 \Gamma(t)=\Gamma_0 g(t),
 \label{eq:formation_rate}
\end{equation}
where $\Gamma_0$ is a constant with units of inverse time and the
dimensionless function $g(t)$ gives the rate relative to $\Gamma_0$.
In particular, $g(t)=1$ corresponds to a constant formation rate $\Gamma_0$.

Next, we consider the number of activity windows which are still open at $t_0$ and meet the survey's selection criteria. We denote this number by $N(t_0)$, and its mean is defined as
\begin{equation}
\bar N(t_0)\equiv\mathrm{E}[N(t_0)] .
\label{eq:mean_snapshot_count}
\end{equation}

In order to evaluate this mean, let us consider an activity window which began at time $b$. Its age at the observation time $t_0$ is $a=t_0-b$. From Equation~\eqref{eq:formation_poisson}, the expected number of windows which begin near $b$ in an infinitesimal interval of width $db$ is $\Gamma(b)\,db$. The probability that one of these windows is still open at $t_0$ is $S(a)$. Furthermore, among the windows which are still open, the probability of meeting the survey's selection criteria other than timing is $D(a)$. Thus, the expected number of windows from this interval which are counted at $t_0$ is given by $\Gamma(b)S(t_0-b)D(t_0-b)\,db$.

We consider start times from $t_0-H$ to $t_0$, where the time $H$ sets how far back we look from the observation and is measured in the same units as $a$. When we change the integration variable from $b$ to $a=t_0-b$, the lower and upper limits become $H$ and $0$, and we reverse their order to cancel the minus sign in $db=-da$. By substituting the formation rate of Equation~\eqref{eq:formation_rate}, we obtain
\begin{equation}
 \begin{aligned}
 \bar N(t_0)
 &=\int_{t_0-H}^{t_0}\!\Gamma(b)S(t_0-b)D(t_0-b)\,db\\
 &=\Gamma_0\int_0^H g(t_0-a)S(a)D(a)\,da .
 \end{aligned}
 \label{eq:master}
\end{equation}

Given the start times, we assume that windows enter the count
independently of one another. Since counting each window of age $a$ with probability $S(a)D(a)$ thins the Poisson process of window starts \citep{EickMasseyWhitt1993,DaleyVereJones2003}, the count follows the Poisson distribution
\begin{equation}
 N(t_0)
 \sim
 {\rm Poisson}\!\left[\bar N(t_0)\right],
 \label{eq:snapshot_poisson}
\end{equation}

and the nondetection probability is given by

\begin{equation}
 P[N(t_0)=0]
 =
 \exp[-\bar N(t_0)].
 \label{eq:null}
\end{equation}

In the case of stationary formation, complete snapshot selection and a sufficiently old population, we can set $g=1$, $D=1$ and $H\to\infty$, which gives

\begin{equation}
 \bar N(t_0)
 =
 \Gamma_0\int_0^\infty S(a)\,da
 =
 \Gamma_0\mu,
 \label{eq:stationary_mean}
\end{equation}

and hence

\begin{equation}
 N(t_0)
 \sim
 {\rm Poisson}(\Gamma_0\mu).
 \label{eq:stationary_snapshot}
\end{equation}

At fixed $\Gamma_0$, two populations with the same mean lifetime have the same snapshot count distribution. Note that we derive the mean lifetime in Equation~\eqref{eq:survival} in Appendix~\ref{app:mean-lifetime}. In Appendix~\ref{app:two-epoch-covariance}, we show which windows contribute to both counts and hence to their covariance.

\subsection{A controlled comparison of lifetime laws}

{In this work, we compare the following survival functions,}
\begin{align}
 S_{\rm exp}(a)
 &=
 e^{-a/\mu},\label{eq:exponential-survival}
 \\
 S_{\rm W}(a)
 &=
 \exp[-(a/\lambda)^k],
 \qquad
 \lambda=
 \frac{\mu}{\Gamma(1+1/k)},
 \label{eq:weibull-survival}
 \\
 S_{\rm L}(a)
 &=
 (1+a/\lambda)^{-\alpha},
 \qquad
 \lambda=
 \mu(\alpha-1),
 \label{eq:lomax-survival}
\end{align}
where we adopt $k=0.5$ and $k=2$ for the Weibull cases and $\alpha=2.5$ for the Lomax case.

{
{ By fixing the mean lifetime $\mu$, we can compare the lifetime shape independently of its effect on the snapshot abundance.}

The exponential survival law in equation~(\ref{eq:exponential-survival})
corresponds to the memoryless lifetime model used in the
stationary birth--death formulation of \citet{Kipping2021}.
The Weibull survival family in equation~(\ref{eq:weibull-survival}) was also used by Balbi and {\v C}irkovi{\'c} (\yearcite{BalbiCirkovic2021}) in order to model technosignature longevity and age-dependent termination.
As for equation~(\ref{eq:lomax-survival}), we adopt the classical Lomax (Pareto type II) family \citep{Lomax1954} as a continuous benchmark with a power-law tail. Power-law longevity itself was already discussed in the context of SETI by Balbi and Grimaldi (\yearcite{BalbiGrimaldi2024}), but their lifetime density is a truncated power law. The Lomax survival law in this work is different in that it extends from zero age to arbitrarily large ages, so that we can simply compare it with the exponential and Weibull cases at finite mean.
}

{
Here, $\lambda$ is the scale of each distribution, and $\Gamma(\cdot)$ in equation~(\ref{eq:weibull-survival}) is the Euler gamma function. We choose the scales as above so that all four models have the same finite mean $\mu$. For the Lomax family, this requires $\alpha>1$. Each of them is a proper lifetime distribution on $T\geq0$.

Let us briefly describe the features of each law. The Weibull law with $k=0.5$ has a stretched-exponential tail, and thus more long-lived windows are retained than in the exponential case. On the other hand, the Weibull law with $k=2$ has a compressed-exponential cutoff around $a\sim\lambda$, which is similar to a Gaussian. In the case of the Lomax law, the survival tail is algebraic, $S_{\rm L}(a)\propto a^{-\alpha}$ at large $a$, and we can test a different way of retaining long-lived windows with this law. We define the hazard, or termination rate, at age $a$ as $-d\ln S(a)/da$. The hazard is constant for the exponential law, while it decreases with age for the Weibull $k=0.5$ and Lomax laws and increases for Weibull $k=2$.

{ With these fixed shape parameters, the Weibull $k=0.5$ and Lomax $\alpha=2.5$ laws also share $\operatorname{Var}(T)=5\mu^2$. Thus, their comparison isolates the differences in the survival tails at fixed mean and variance.}
}

\section{Survival and emission in repeated observations}\label{sec:temporal}

In this section, we first review standard results for survival and for two-state emission (Sections~\ref{sec:lagcov} and~\ref{sec:intermittent}), and then show our new results (Sections~\ref{sec:twoclocks} and~\ref{sec:three-epoch-identity}).

\subsection{Lag covariance probes the survival tail}\label{sec:lagcov}

\begin{figure*}
  \centering
  \includegraphics[width=0.98\textwidth]{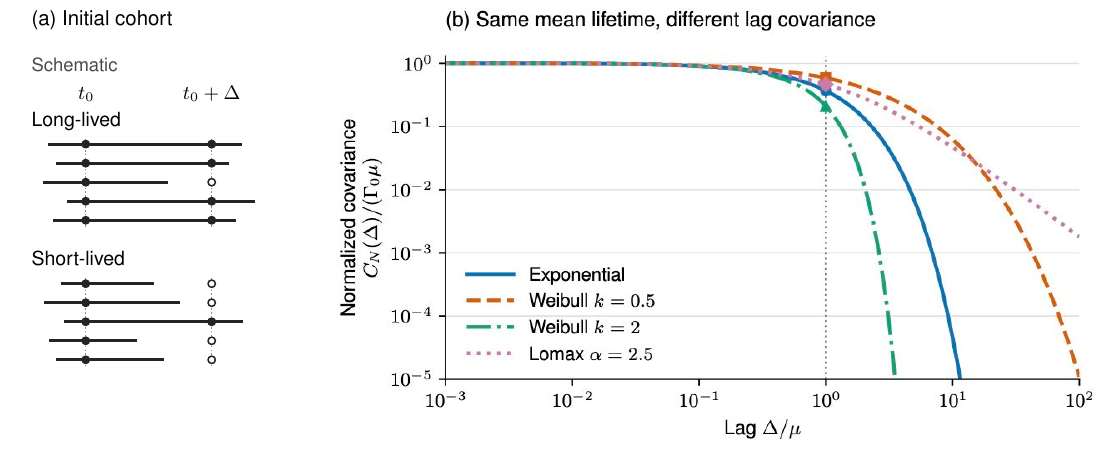}
  \caption{(a) Evolution of the windows present at the first epoch for a long-lived (top) and a short-lived (bottom) population. At each epoch, filled circles denote windows that remain active and open circles those that have ended. (b) Normalized count covariance $G(\Delta)$ for the four lifetime laws at fixed mean lifetime $\mu$ and formation rate. The symbols give the covariance at $\Delta=\mu$.\\
{Alt text: A diagram shows four of five windows surviving in the long lived population and one in the short lived population. Four covariance curves separate near the mean lifetime.}}
  \label{fig:lag}
\end{figure*}

With a repeat observation, we can ask how many of the activity windows open on the first visit are still open on the second. The expected fraction depends on the time between visits and on the lifetime distribution. As an illustration, in Figure~\ref{fig:lag}(a), we show a long-lived and a short-lived population, each of which has five open windows at the first observation. At the second observation, four of those windows are still open in the long-lived population, while only one is still open in the short-lived population.

With complete selection, $N(t)$ and $N(t+\Delta)$ count the activity windows still open at the two observation times. Since a window that lasts through both observations contributes to both counts, the two counts are correlated. Under stationary Poisson formation and independent lifetimes, the covariance is equal to the expected number of these shared windows \citep{EickMasseyWhitt1993}, that is,

\begin{equation}
 \begin{split}
 C_N(\Delta)
 &\equiv {\rm Cov}[N(t),N(t+\Delta)]\\
 &=\Gamma_0\int_0^\infty S(a+\Delta)\,da\\
 &=\Gamma_0\int_\Delta^\infty S(u)\,du\\
 &=\Gamma_0\mathrm{E}[(T-\Delta)_+].
 \end{split}
 \label{eq:covariance}
\end{equation}

Here, $(x)_+=\max(x,0)$. We derive Equation~\eqref{eq:covariance} in Appendix~\ref{app:two-epoch-covariance}.
At zero lag, $C_N(0)=\Gamma_0\mu$. A window present at the first observation has age $a$ and remaining lifetime $R=T-a$. By dividing $C_N(\Delta)$ by $C_N(0)$, we obtain its probability of surviving another $\Delta$, which we call the residual-survival function,
\begin{equation}
G(\Delta)\equiv P(R>\Delta)
=\frac{C_N(\Delta)}{C_N(0)}
=\frac{1}{\mu}\int_\Delta^\infty S(u)\,du.
\label{eq:residual}
\end{equation}
Long-lived windows appear more often in the initial sample. In Appendix~\ref{app:residual-derivation}, we derive $G$ by averaging over the ages at the first observation, and give the four functions plotted in Figure~\ref{fig:lag}(b).

If $S$ is continuous, we can differentiate the integral in Equation~\eqref{eq:covariance} with respect to its lower limit, and we obtain
\begin{equation*}
 \begin{aligned}
  \frac{d C_N(\Delta)}{d\Delta}
  &=\Gamma_0\frac{d}{d\Delta}\int_\Delta^\infty S(u)\,du\\
  &=-\Gamma_0\left.S(u)\right|_{u=\Delta}\\
  &=-\Gamma_0 S(\Delta).
 \end{aligned}
\end{equation*}
This means that the magnitude of the slope divided by $\Gamma_0$ is equal to $P(T>\Delta)$, that is, the probability that a newly formed window lasts longer than $\Delta$. We use this relation in Section~\ref{sec:twoclocks}, where we look for a lifetime law of continuously emitting sources whose detection counts at two epochs have the same joint distribution as those of intermittent sources.

In Figure~\ref{fig:lag}(b), we can see that the curves at equal mean lifetime almost overlap at short lags, and they start to separate around $\Delta\sim\mu$. In that range, the Weibull $k=2$ law loses its shared windows fastest. A larger fraction of the original windows survives under the stretched-exponential and Lomax laws. In a single snapshot, however, all four populations give the same count distribution at fixed $\Gamma_0$ and $\mu$. Increasing the interval between visits can make the curves easier to distinguish, at the cost of fewer windows surviving both visits. In Section~\ref{sec:observingbaseline}, we examine whether the number of associated pairs at accessible lags is sufficient to measure these differences.

\subsection{Intermittent emission and observed temporal correlation}\label{sec:intermittent}

An extant window is ON when it emits toward the observer and OFF during temporary interruptions. We describe the switching by a stationary two-state continuous-time Markov chain (CTMC) with OFF-to-ON rate $r_{\rm on}$ and ON-to-OFF rate $r_{\rm off}$, which gives exponential OFF and ON durations with means $1/r_{\rm on}$ and $1/r_{\rm off}$, respectively \citep{Bena2006}. Let $q$ be the stationary ON fraction. Since, on average, as many windows switch ON as switch OFF per unit time, we obtain
\begin{equation*}
 (1-q)r_{\rm on}=q\,r_{\rm off},\qquad
 q=\frac{r_{\rm on}}{r_{\rm on}+r_{\rm off}}.
\end{equation*}

Let $X(t)=1$ denote ON and $X(t)=0$ denote OFF. For a window that is ON at $t$, let $p_{11}(\Delta)$ be the probability that it is ON at $t+\Delta$. Since windows switching ON increase this probability and windows switching OFF decrease it, $p_{11}$ obeys
\begin{equation*}
 \begin{aligned}
  \frac{dp_{11}}{d\Delta}
  &=r_{\rm on}(1-p_{11})-r_{\rm off}p_{11}\\
  &=-(r_{\rm on}+r_{\rm off})(p_{11}-q).
 \end{aligned}
\end{equation*}
The excess ON probability $p_{11}-q$ falls to $1/e$ of its initial value in one correlation time, $\tau_{\rm c}=1/(r_{\rm on}+r_{\rm off})$. Since $p_{11}(0)=1$, the solution is $p_{11}(\Delta)=q+(1-q)e^{-\Delta/\tau_{\rm c}}$. Note that this probability includes windows that switch OFF and return to ON between observations. By multiplying it by the probability $q$ that the first visit finds the window ON, we obtain the joint ON probability,

\begin{equation}
 \begin{aligned}
 J_{\rm on}(\Delta)
 &=P[X(t)=1,X(t+\Delta)=1]\\
 &=q\,p_{11}(\Delta)\\
 &=q^2+q(1-q)e^{-\Delta/\tau_{\rm c}}.
 \end{aligned}
 \label{eq:jon}
\end{equation}

This probability approaches $q$ at zero lag and $q^2$ at long lags. If we assume independent survival and emission, independent histories across windows and complete recovery of ON sources, the detected-count covariance $C_{\rm det}(\Delta)$ counts the windows that both survive and emit at the two epochs as follows.

\begin{equation}
 \begin{aligned}
 C_{\rm det}(\Delta)
 &=\underbrace{C_N(\Delta)}_{\substack{\text{present at}\\\text{both epochs}}}
 \times\underbrace{J_{\rm on}(\Delta)}_{\substack{\text{ON at}\\\text{both epochs}}}\\
 &=\Gamma_0\left[\int_\Delta^\infty S(u)\,du\right]
 J_{\rm on}(\Delta).
 \end{aligned}
 \label{eq:detcov}
\end{equation}

By dividing this by $C_{\rm det}(0)=\Gamma_0\mu q$, which is the expected number of windows detected at a single epoch, we obtain the conditional probability of detecting the same window again,
\begin{equation}
\begin{aligned}
\frac{C_{\rm det}(\Delta)}{C_{\rm det}(0)}
&=\underbrace{\frac{1}{\mu}\int_\Delta^\infty S(u)\,du}_{\text{still open}}
\;\underbrace{\frac{J_{\rm on}(\Delta)}{q}}_{\text{still ON}}\\
&=G(\Delta)\,p_{11}(\Delta)\equiv\rho(\Delta).
\end{aligned}
\label{eq:redetect}
\end{equation}
Here, the first factor is the probability that a window open at the first epoch is still open at the second, and the second factor is the probability that a window ON at the first epoch is ON again.

\begin{figure*}
\centering
\includegraphics[width=0.96\textwidth]{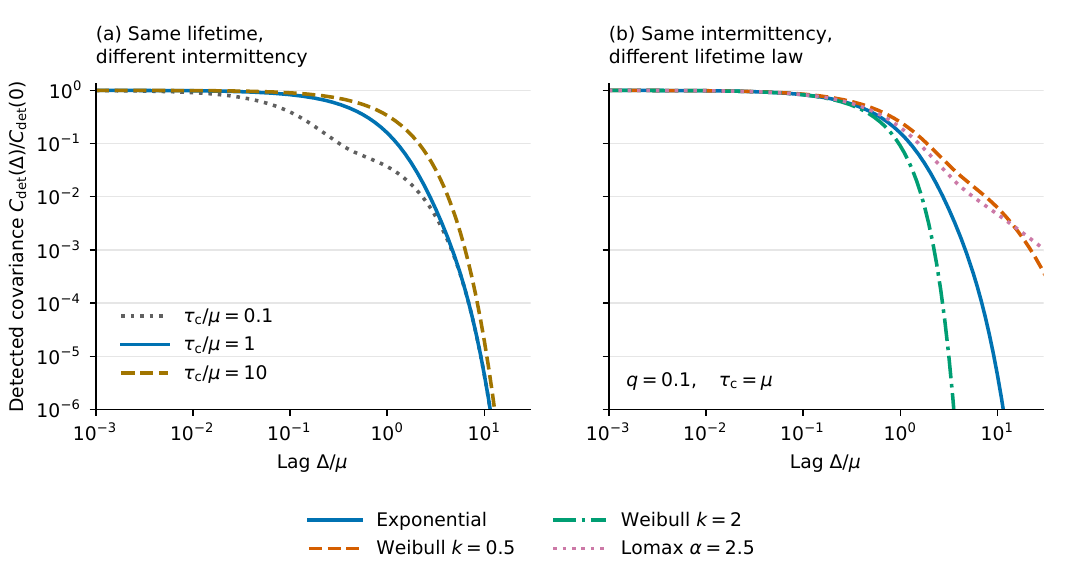}
\caption{Normalized covariance of detected counts at ON fraction $q=0.1$. (a) Exponential lifetimes with $\tau_{\rm c}/\mu=0.1,1,10$. (b) Four equal-mean lifetime laws with $\tau_{\rm c}=\mu$. The ordinate is the re-detection probability of Equation~\eqref{eq:redetect}.\\
{Alt text: Two line plots show that slower switching raises recurrence at intermediate lags and that the lifetime laws diverge at longer lags.}}
\label{fig:mixedclocks}
\end{figure*}

In Figure~\ref{fig:mixedclocks}(a), we show the case in which the lifetime law is exponential and $q=0.1$, while $\tau_{\rm c}/\mu$ is varied between 0.1, 1 and 10. We can see that, at $\Delta=\mu$, the normalized covariance rises from 0.037 to 0.159 and 0.336 as the switching becomes slower. The emission factor approaches $q$ at $\Delta\gg\tau_{\rm c}$, while the recurrence is still reduced by survival. Next, in Figure~\ref{fig:mixedclocks}(b), we fix $q=0.1$ and $\tau_{\rm c}=\mu$. In this case, the four equal-mean survival curves are multiplied by the same emission factor, and thus the differences seen in Figure~\ref{fig:lag}(b) are preserved. By comparing Figure~\ref{fig:mixedclocks}(a) with Figure~\ref{fig:mixedclocks}(b), we can see that the recurrence changes as much when we change the intermittency at a fixed lifetime law as when we change the lifetime law at fixed intermittency. This means that we cannot tell from a single recurrence curve whether its decline is due to survival or emission. In Section~\ref{sec:twoclocks}, we show that this ambiguity is exact.

The two-state chain describes stochastic switching through its ON fraction and correlation time. For example, interstellar scintillation can make an intrinsically steady narrowband signal intermittent near threshold \citep{CordesLazioSagan1997,Brzycki2023}. The reobservation history of the Wow signal has also been tested with a stochastic repeater \citep{KippingGray2022}. On the other hand, there are also periodic or geometric windows which are caused by planetary rotation, beam scanning, or transmissions aligned with planetary conjunctions \citep{Suresh2023,Fan2025,Sheikh2025}. If the emission is periodic, the conditional ON probability still varies with phase even at long lags. In the following, we only consider stochastic switching with a finite correlation time, in which case this probability tends to $q$.

\subsection{Equivalent lifetime distributions at two epochs}
\label{sec:twoclocks}
Suppose that we see a source on the first visit and miss it on the second. We cannot immediately tell whether the source has stopped transmitting permanently or it is just passing through an OFF interval. The question of this subsection is whether these two cases can be distinguished if we vary the separation between two visits. The answer is negative. As we show below, for stationary Poisson formation, any population with a given lifetime law and independent two-state Markov emission has an always-emitting counterpart, and both populations have the same joint distribution of snapshot and two-epoch counts at every lag.

First, we divide the detected windows into three groups, that is, windows seen only at the first epoch, windows seen only at the second epoch, and windows seen at both epochs. The mean counts of these groups are $m[1-\rho(\Delta)]$, $m[1-\rho(\Delta)]$ and $m\rho(\Delta)$, respectively. Here, $m=\Gamma_0\mu q$ is the mean single-epoch count, and $\rho(\Delta)=G(\Delta)\,p_{11}(\Delta)$ is the re-detection probability in Equation~\eqref{eq:redetect}. Since each window belongs to only one group and the three counts are independent Poisson variables (Appendix~\ref{app:equivalence}), their joint distribution is specified only by $m$ and $\rho(\Delta)$. Thus, two populations which have the same values of these quantities give the same two-epoch statistics. This is because the data constrain only the product of the survival factor $G$ and the emission factor $p_{11}$.

As an example, let us consider a population A which has exponential lifetimes of mean $\mu$. In this population, the windows are ON for one tenth of the time ($q=0.1$), and the switching correlation time is shorter than the mean lifetime ($\tau_{\rm c}=0.1\mu$). Next, we consider a population B which has the same formation rate as population A, but every window emits throughout its lifetime. In population B, 99\% of the windows have exponential lifetimes of mean $\mu/11$ at birth, and the remaining 1\% have exponential lifetimes of mean $\mu$. We found that this mixture reproduces both $m$ and $\rho(\Delta)$ of population A at every lag (Appendix~\ref{app:equivalence}). Therefore, we cannot distinguish the two populations even if we choose any separation between two epochs. In other words, switch-offs in population A appear in population B as the endings of short-lived windows.

\begin{figure*}[!t]
\centering
\includegraphics[width=0.96\textwidth]{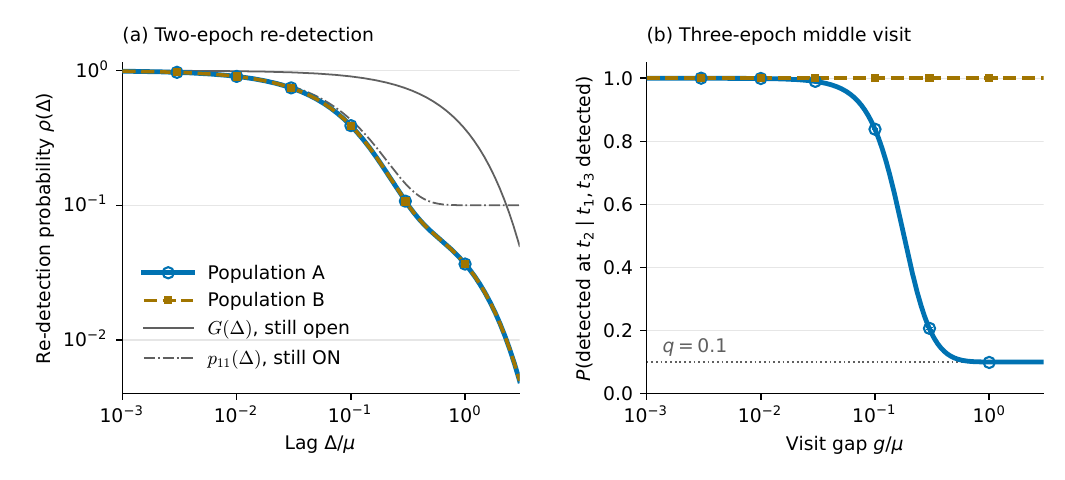}
\caption{Re-detection of populations A and B with two and three visits. Population A has exponential lifetimes of mean $\mu$ and two-state Markov emission with $q=0.1$ and $\tau_{\rm c}=0.1\mu$. Windows in population B form at the same rate and remain ON throughout their lifetimes. Of the windows born in B, 99\% have exponential lifetimes of mean $\mu/11$ and 1\% have exponential lifetimes of mean $\mu$. (a) The two populations give the same $\rho(\Delta)$ at all lags. For A, the thin gray lines show the factors entering $\rho$, the residual survival $G(\Delta)$ (solid) and the conditional ON probability $p_{11}(\Delta)$ (dash-dot). (b) Probability of detection on the middle visit given detection at both endpoints, for visits at $0$, $g$ and $2g$ and complete recovery. This probability is unity for B and tends to $q$ (dotted line) at long gaps for A. The symbols give results from simulations of individual windows, with 95\% binomial confidence intervals.\\
{Alt text: The curves for the two populations overlap in the first panel. In the second panel the middle detection probability remains at one for persistent emission and falls toward one tenth for intermittent emission.}}
\label{fig:two-vs-three-epochs}
\end{figure*}

In Figure~\ref{fig:two-vs-three-epochs}(a), we show the re-detection curves of the two populations. In the case of population A, the curve is given by the product of the residual survival $G(\Delta)$ and the conditional ON probability $p_{11}(\Delta)$ (gray curves). We can see that the emission factor $p_{11}$ approaches $q$ over several correlation times, and then the survival factor $G$ ends the curve around $\Delta\sim\mu$. On the other hand, population B gives the same curve only from survival. In this case, the early fall is produced by the short-lived windows. Although the long-lived windows are only 1\% of births, they are 10\% of the windows present at any time, which is the same fraction as $q$, and thus they carry the curve at long lags. We also confirmed that simulations of individual windows (symbols) follow both curves.

If we interpret the data as population B, we obtain a mean lifetime of $\mu/10$, which is only one tenth of the true value. In general, the rate at which the recurrence falls at short lags is given by the sum of the ending rate $1/\mu$ and the switch-off rate $r_{\rm off}$. Thus, if we read the lifetime from this rate without taking the intermittency into account, we measure $1/\mu+r_{\rm off}$ rather than $1/\mu$, and we underestimate the lifetime.

This correspondence is not special to this example. Under stationary Poisson formation, any population with independent two-state Markov emission and complete recovery has a persistent counterpart which gives the same two-epoch data, and its survival function, mean lifetime and formation rate are given by
\begin{equation}
\begin{aligned}
\tilde S(\Delta)&=-\tilde\mu\,\rho'_+(\Delta),\\
\frac{1}{\tilde\mu}&=\frac{1}{\mu}+r_{\rm off},\qquad
\tilde\Gamma_0=\frac{\Gamma_0 q\mu}{\tilde\mu}.
\end{aligned}
\label{eq:equivalent-survival}
\end{equation}
We use the right derivative $\rho'_+(\Delta)$ so that the relation holds even at jumps in the lifetime distribution. Each quantity is fixed by one condition. First, the survival function $\tilde S$ is chosen so that the residual survival of the persistent population, which is its re-detection probability, equals $\rho(\Delta)$. Second, imposing $\tilde S(0)=1$ fixes the mean lifetime $\tilde\mu$. In the persistent population, a switch-off of the original source counts as the end of a window. Finally, the formation rate $\tilde\Gamma_0$ is determined so that the single-epoch mean $m$ is the same. We give the derivation in Appendix~\ref{app:equivalence}, where we also show that $\tilde S$ is a survival function for any choice of the original lifetime law.

If we restrict the fit to a single exponential lifetime law, mixtures such as population B are excluded by construction. However, even in the general case, we can distinguish some families from the measured shape of the recurrence curve. In the case of exponential, Weibull $k=0.5$ and Lomax lifetimes, $G$ is completely monotone. Since $p_{11}$ is also completely monotone, their product is completely monotone, and thus it is log-convex for every choice of parameters. On the other hand, in the case of the Weibull $k=2$ law, the recurrence curve can be log-concave at lags where $p_{11}$ has flattened because the hazard increases. Such a curvature cannot be produced only by the Markov switching factor. Furthermore, if the recovery is complete, a third visit also distinguishes populations A and B observationally (Section~\ref{sec:three-epoch-identity}).

\subsection{Intermittency information from three epochs}
\label{sec:three-epoch-identity}

A third visit gives us a way to distinguish the two populations. If emission and signal recovery are independent of lifetime, the probability of detecting a window at $t_2$, given that we detect it at $t_1$ and $t_3$, is independent of both the lifetime distribution and the abundance.

A detection of the same window at $t_1$ and $t_3$ establishes that it was present at $t_2$, since $t_1<t_2<t_3$ and a window cannot reopen once it has ended. For point samples with complete recovery, Equation~\eqref{eq:history-all} gives the expected count for all three visits and the count for the two endpoints. By taking the ratio of the two expected counts, we obtain the probability that a window detected at $t_1$ and $t_3$ is also detected at $t_2$,
\begin{equation}
\begin{aligned}
&P(\mbox{detected at } t_2 \mid \mbox{detected at } t_1 \mbox{ and } t_3)\\
&\qquad =\frac{p_{11}(\Delta_{12})\,p_{11}(\Delta_{23})}{p_{11}(\Delta_{13})},
\end{aligned}
\label{eq:bridge}
\end{equation}
where $\Delta_{mn}=t_n-t_m$. We can see that both the lifetime and the abundance cancel in this ratio. This ratio is a probability because the windows detected at all three epochs are a subset of those detected at both endpoints, and thus it lies between zero and one (Appendix~\ref{app:middle-visit}). The same idea is used in capture--recapture models in order to separate survival from detection \citep{Cormack1964,Jolly1965,Seber1965}. In that context, ON/OFF switching corresponds to Markovian temporary emigration, while closely spaced scans within widely spaced visits correspond to the robust design \citep{Pollock1982,Kendall1997}.

Let us consider the case in which the observations are spaced by equal gaps $g$. In this case, equation~(\ref{eq:bridge}) gives a middle-visit probability of $p_{11}(g)^2/p_{11}(2g)$. First, at short gaps ($g\ll\tau_{\rm c}$), a window which is ON at $t_1$ is usually still ON at $t_2$. In order to miss it at $t_2$ and see it again at $t_3$, the state has to change twice within the two gaps. Thus, the probability of a middle-visit detection is close to unity, and the leading deficit is $q(1-q)(g/\tau_{\rm c})^2$ (Appendix~\ref{app:middle-visit}). This means that we gain little from a third observation at such short intervals. On the other hand, for $g\gg\tau_{\rm c}$, the three emission states are nearly independent, and the middle-visit probability approaches the fraction of time spent ON, $q$, regardless of $\tau_{\rm c}$. These two limits give $\tau_{\rm c}$ from the location of the decline and $q$ from the long-gap limit.

Equation~(\ref{eq:bridge}) was derived for the two-state Markov model of Section~\ref{sec:intermittent}. However, the cancellation of the lifetime factor is more general. Let us consider any stationary emission process which is independent of lifetime, with permanent termination of the window. We write $J_2(t_1,t_3)$ for the probability that an extant window emits toward the observer at both $t_1$ and $t_3$, and $J_3(t_1,t_2,t_3)$ for the corresponding probability for all three epochs. The expected number of windows detected at $t_1$ and $t_3$ consists of three factors. First, the mean number of windows present per target at $t_1$ is $\lambda_\star$. Second, a fraction $G(\Delta_{13})$ of them survive until $t_3$, and these windows are also extant at $t_2$. Third, since emission is independent of the lifetime, a fraction $J_2$ of the surviving windows emit at both epochs. Thus, the expected number is $\lambda_\star G(\Delta_{13})J_2$. In the case of windows detected at all three epochs, the survival requirement is the same and only the emission factor changes to $J_3$, which gives $\lambda_\star G(\Delta_{13})J_3$. Since the two counts share the endpoints $t_1$ and $t_3$, they contain the same survival factor $G(\Delta_{13})$. Thus, this factor cancels in the ratio, and we obtain
\begin{equation}
\begin{aligned}
&P(\mathrm{detected\ at}\ t_2 \mid \mathrm{detected\ at}\ t_1\ \mathrm{and}\ t_3)\\
&\qquad = \frac{J_3(t_1,t_2,t_3)}{J_2(t_1,t_3)} .
\end{aligned}
\label{eq:middle-general}
\end{equation}
In the case of the two-state chain, we have $J_2=q\,p_{11}(\Delta_{13})$ and $J_3=q\,p_{11}(\Delta_{12})\,p_{11}(\Delta_{23})$, and thus equation~(\ref{eq:middle-general}) reduces to equation~(\ref{eq:bridge}). This means that the middle-visit probability measures only the emission process, whatever its form is. Only the form of equation~(\ref{eq:bridge}) is specific to the two-state chain.

We can also take incomplete recovery into account in a similar way. We assume that a window which is extant and ON at epoch $m$ is recovered with probability $\epsilon_m$, independently between epochs. In this case, the factors $\epsilon_1\epsilon_3$ cancel, and we obtain
\begin{equation}
\begin{aligned}
&P(\mathrm{detected\ at}\ t_2 \mid \mathrm{detected\ at}\ t_1\ \mathrm{and}\ t_3)\\
&\qquad = \epsilon_2\,\frac{p_{11}(\Delta_{12})\,p_{11}(\Delta_{23})}{p_{11}(\Delta_{13})} .
\end{aligned}
\label{eq:middle-recovery}
\end{equation}
This ratio approaches $\epsilon_2$ when both gaps are short compared with $\tau_{\rm c}$, while it approaches $\epsilon_2 q$ when both gaps are long. Thus, if the efficiency at the middle visit is the same in the two regimes, we obtain $q$ by dividing the long-gap limit by the short-gap limit. Furthermore, if $\epsilon_2$ is calibrated independently, we can also obtain the conditional emission probability at each observed pair of gaps. Next, we consider the case in which the efficiency $\epsilon$ varies from window to window. Here, we assume that $\epsilon$ is independent of lifetime and emission and that the recovery trials are independent for a given $\epsilon$. In this case, windows with higher efficiencies are more likely to be recovered at both endpoints. As a result, for this selected sample, the appropriate factor is not $\epsilon_2$ but $\mathrm{E}[\epsilon^3]/\mathrm{E}[\epsilon^2]$. This means that we would overestimate the emission persistence if we divided by the population mean efficiency. Fortunately, this effective factor does not depend on the spacing, and it cancels when $q$ is measured from the ratio of the long-gap limit to the short-gap limit. It is also possible to measure it directly if we inject the same signal at all three visits (Section~\ref{sec:scope}).

In actual data, we estimate the conditional detection probability by counting how many of the windows detected at both endpoints are also seen in the middle. Once the number of windows detected at both endpoints is given, the middle-visit count obeys the binomial law in Equation~\eqref{eq:history-binomial}. We show in Appendix~\ref{app:history} how middle-visit detections and misses enter the full likelihood as separate histories.

In Figure~\ref{fig:two-vs-three-epochs}(b), we show the result when we apply Equation~\eqref{eq:bridge} to populations A and B of Section~\ref{sec:twoclocks} with equal gaps $g$. In the case of population B, the probability is one at every gap because every window detected at both ends is extant and ON in the middle. On the other hand, in the case of population A, the probability decreases to $q=0.1$ for $g\gg\tau_{\rm c}$. Thus, although the two populations give identical two-epoch counts, their middle-visit fractions differ by a factor of ten once the gap exceeds a few correlation times.

In the Markov model, however, one pair of gaps gives only one middle-visit probability and thus only one constraint on $q$ and $\tau_{\rm c}$. Different lifetimes and switching rates can even reproduce the full detection histories at a single spacing (Appendix~\ref{app:history}). To constrain both timescales, the middle-visit fraction should be measured at several spacings and fitted together with the two-epoch recurrence curve. For a different switching process, the corresponding relation involves its own two- and three-epoch emission probabilities.

\subsection{From population memory to an observable}\label{sec:observable}

In the stationary Poisson model, the covariance $C_N(\Delta)$ in Equation~\eqref{eq:covariance} is the mean number of activity windows present at both epochs. The detected-count covariance $C_{\rm det}(\Delta)$ in Equation~\eqref{eq:detcov} includes the requirement that a window emit at both epochs. The re-detection probability $\rho(\Delta)$ in Equation~\eqref{eq:redetect} gives the fraction of first-epoch detections expected to recur after a lag $\Delta$.

A survey records individual detections. By matching detections of the same activity window across epochs, we can count the pairs directly. With complete recovery, the mean number of matched pairs per target equals $C_{\rm det}(\Delta)$. For incomplete recovery, the expected count also depends on the probability of recovering the signal at both epochs. Survival, emission and recovery enter both the analysis of the GBT null result in Section~\ref{sec:price} and the likelihood for simulated repeat detections in Section~\ref{sec:ident}.

Let $i$ label a survey target and $w$ an activity window at that target. We set $Y_{iw}(t_m)=1$ if window $w$ at target $i$ is detected at epoch $t_m$ and $Y_{iw}(t_m)=0$ otherwise. The pair count is then
\begin{equation}
 K_{mn}=\sum_i\sum_wY_{iw}(t_m)Y_{iw}(t_n).
 \label{eq:paircount}
\end{equation}
Since each product contributes one when the same source is detected at both epochs, $K_{mn}$ counts repeat detections across the survey. Here, the inner sum over $w$ combines windows within a target, while the outer sum over $i$ combines targets.

We denote by $\lambda_{\star,i}$ the mean number of sources which are present around target $i$ at the first epoch. Note that this number includes the sources which are OFF or missed by the survey. We consider two observations at $t_m$ and $t_n$, and their separation is $\Delta_{mn}=t_n-t_m\geq0$.

{ Recovery losses are taken into account through $\epsilon_{i,mn}$, which is the probability of recovering a source at target $i$ at both epochs conditional on its being present and ON at both. This probability accounts for limited sensitivity and losses in the search procedure, and complete recovery corresponds to $\epsilon_{i,mn}=1$.}

We assume a common lifetime and intermittency model across targets, independent survival and emission, and separable survey recovery. The probability that an initially present window is detected at both epochs is then $G(\Delta_{mn})J_{\rm on}(\Delta_{mn})\epsilon_{i,mn}$, with $G$ the residual survival of Equation~\eqref{eq:residual}. To predict the number of pairs, we multiply this probability by the mean number of windows $\lambda_{\star,i}$ at each target and sum over targets.

If the source populations are independent Poisson populations and each source is selected independently, the pair count obeys
\begin{align}
 K_{mn}&\sim{\rm Poisson}(\Lambda_{mn}),\\
 \Lambda_{mn}&=\sum_i\lambda_{\star,i}
 G(\Delta_{mn})J_{\rm on}(\Delta_{mn})\epsilon_{i,mn}.
 \label{eq:pairmean}
\end{align}
For a stationary population with formation rate $\Gamma_0$ per target, $\lambda_\star=\Gamma_0\mu$. Equation~\eqref{eq:residual} gives $\lambda_\star G(\Delta)=\Gamma_0\int_\Delta^\infty S(u)\,du=C_N(\Delta)$. With complete recovery, the mean pair count per target is therefore $C_N(\Delta)J_{\rm on}(\Delta)=C_{\rm det}(\Delta)$ by Equation~\eqref{eq:detcov}. Each matched window contributes to the detected counts at both epochs, giving the covariance in the Poisson model (Appendix~\ref{app:two-epoch-covariance}).

For this measurement, we need reliable associations across observations and a calibration of the joint recovery probability $\epsilon_{i,mn}$. If a catalog has only a detection or a non-detection for each target, a different likelihood is required because such a catalog records only whether at least one source was detected at the target.

\section{Transmitter prevalence in the GBT L-band survey}\label{sec:price}

At a fixed ON fraction, the GBT L-band null result gives different upper limits on transmitter prevalence depending on the emission correlation time. A candidate in the search of \citet{Price2020} had to appear in all three on-source scans of an ABACAD visit. We use the spacings within visits and the intervals between visits to calculate the chance that an intermittent transmitter meets this condition in at least one visit.

\subsection{A persistent-transmitter reference}\label{sec:persistent-ref}

We use the GBT L-band null result of \citet{Price2020}. From the L-band observation list in their supplementary table~1 \citep{BLData2019}, we select 882 distinct central target labels and 1013 complete ABACAD cadences. We count each distinct catalog label for the central target as one trial, although the correspondence between labels and physical systems is only approximate. In an ABACAD cadence, each of the three nominal five-minute scans of target A is followed by a scan of a reference field (B, C or D). The observations cover 1.10--1.90 GHz over a total of 506.5 hr, with a search for linear frequency drifts satisfying $|\dot\nu|\leq4\,{\rm Hz\,s^{-1}}$.

Let $n_i$ denote the number of ABACAD cadences for target $i$, which satisfies
\begin{equation*}
 \sum_{i=1}^{882} n_i = 1013.
\end{equation*}

{ For a target hosting an eligible transmitter that survives and stays ON throughout the observations, let $\eta$ be the effective probability of recovering its signal. This target-level factor describes detection anywhere in the survey, while the related quantity $\epsilon_{i,mn}$ in Section~\ref{sec:observable} describes recovery at both epochs of a specified pair. In this work, we adopt the common scalar reference $\eta=0.127$ from \citet{Margot2023}, which is a drift-range-adjusted estimate inferred from a BL-like analysis of different data. They measured a 5.7\% recovery for a BL-like pipeline over drift rates within $\pm8.88\,{\rm Hz\,s^{-1}}$ and rescaled it linearly to the $\pm4\,{\rm Hz\,s^{-1}}$ range of \citet{Price2020}. The limits below are inversely proportional to this efficiency.}

Let $f$ be the probability that a target hosts such an eligible persistent transmitter. Then, a target yields a detection with probability $f\eta$, and its nondetection probability is $(1-f)+f(1-\eta)=1-f\eta$, which accounts for either the absence of a transmitter or the failure to recover its signal. For $N_\star=882$ independent targets with the same $f$ and $\eta$, the number of detected targets obeys $K\sim\mathrm{Binomial}(N_\star,f\eta)$. Thus, the probability of zero detections is
\begin{equation}
 P_0(f)\equiv P(K=0\mid f,\eta)=(1-f\eta)^{882}.
 \label{eq:pricebase}
\end{equation}
{ Here, the exponent counts distinct targets because the presence of a transmitter is shared by repeated observations of a target. We take into account the additional temporal opportunities from those observations below.}

For the observed $K=0$, we obtain an exact one-sided 95\% binomial confidence upper limit by setting $P_0(f_{95})=0.05$. This means that values $f>f_{95}$ would give a probability below 5\% of obtaining zero detections under the assumed model. By solving this, we obtain
\begin{equation}
 f_{95}=\frac{1-0.05^{1/882}}{0.127}=0.02670.
 \label{eq:267}
\end{equation}
This value reproduces the 2.7\% reinterpretation of \citet{Margot2023}, whose upper-limit formula already divides by the pipeline efficiency and a transmitter duty cycle, for persistent, in-band, narrowband transmitters above the relevant equivalent isotropic radiated power (EIRP) threshold. For the GBT observations of \citet{Price2020}, this threshold is $2.1\times10^{12}$~W at 50~pc. We use this limit as the reference for intermittent transmitters.

\subsection{Within-cadence persistence and repeat visits}

First, we sample the emission state at three instants separated by $\delta_{\rm ON}=10$ minutes. The probability of finding the source ON at the first two samples is $J_{\rm on}(\delta_{\rm ON})=q\,p_{11}(\delta_{\rm ON})$ (Equation~\eqref{eq:jon}). By the Markov property, the probability of finding it ON at all three is
\begin{equation}
 \begin{aligned}
 p_{3{\rm ON}}
 &=J_{\rm on}(\delta_{\rm ON})p_{11}(\delta_{\rm ON})\\
 &=q\left[q+(1-q)e^{-\delta_{\rm ON}/\tau_{\rm c}}\right]^2.
 \end{aligned}
 \label{eq:allon}
\end{equation}
Note that a source can switch OFF and back ON between samples. In Figure~\ref{fig:priceanchor}(a), we show $p_{3{\rm ON}}$ for $q=1$, 0.3 and 0.1. When $\tau_{\rm c}\ll\delta_{\rm ON}$, the samples are effectively independent and thus $p_{3{\rm ON}}\simeq q^3$. On the other hand, when $\tau_{\rm c}\gg\delta_{\rm ON}$, the source usually stays in the same state across all three samples and $p_{3{\rm ON}}\to q$. During a scan of duration $d$, a stationary source has probability $(1-q)\exp(-q d/\tau_{\rm c})$ of remaining OFF for the entire scan. For $q=0.1$ and $d=5$ minutes, 54.6\% of scans contain no emission even at a correlation time of $\tau_{\rm c}=1$ minute. When a scan covers many ON and OFF intervals, the mean power approaches $q$ times the ON-state power. For a finite scan, the fraction of time spent ON and the detection threshold determine whether the signal is recovered. At $\tau_{\rm c}<d$, the curves show the result for point samples.

Although the ABACAD rule samples the target three times, it retains only signals seen in all three scans. A signal seen on the first and third scans and missed on the middle scan is discarded. We need both histories to measure intermittency at the scan spacing from the fraction in Equation~\eqref{eq:bridge}.

With one cadence per target, the detection probability is $f\eta p_{3{\rm ON}}$. By inverting the zero-detection probability as in Section~\ref{sec:persistent-ref}, we obtain the upper limit shown by the thin curves in Figure~\ref{fig:priceanchor}(b),
\begin{equation*}
 f_{95}=\frac{1-0.05^{1/882}}{\eta p_{3{\rm ON}}}
       =\frac{0.02670}{p_{3{\rm ON}}}.
\end{equation*}
At $q=0.3$, the short- and long-correlation limits give $p_{3{\rm ON}}\simeq0.027$ and 0.3, respectively, and prevalence limits of 99 and 8.9\%. Furthermore, at $q=0.1$ and $\tau_{\rm c}=\delta_{\rm ON}$, $p_{3{\rm ON}}=0.0186$ gives a formal $f_{95}=1.44$, which means that even $f=1$ is compatible with zero detections.

\newsavebox{\gbtlimitfigure}
\begin{figure*}
\centering
\sbox{\gbtlimitfigure}{\includegraphics[width=0.98\textwidth]{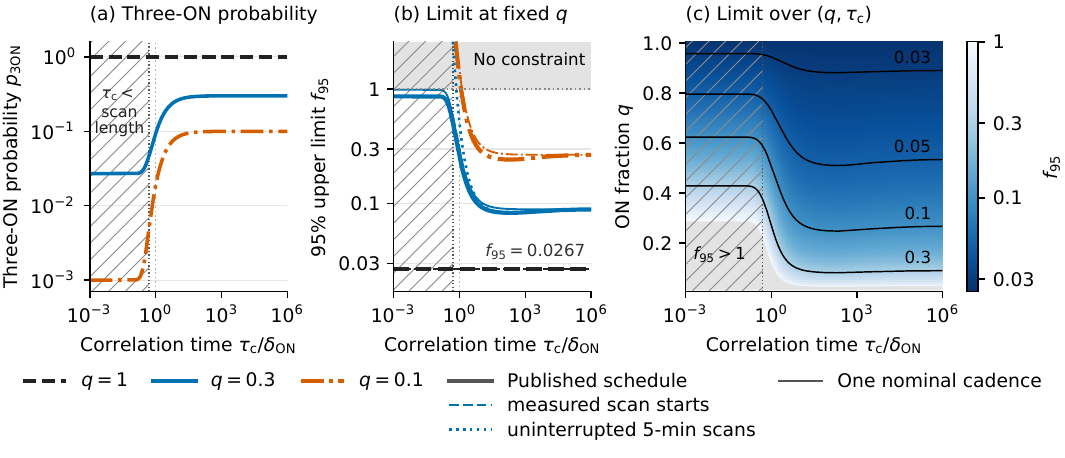}}%
\setlength{\unitlength}{\dimexpr\wd\gbtlimitfigure/1000\relax}%
\leavevmode\rlap{\usebox{\gbtlimitfigure}}%
\begin{picture}(1000,0)
 \put(371.5,232.0){\color{black!55}\linethickness{0.40pt}%
   \multiput(0,0)(6.4,0){29}{\line(1,0){3.2}}}
\end{picture}
\caption{GBT L-band limits for windows that outlive the survey (nominal spacing between A-scan starts $\delta_{\rm ON}=10$ min, $\eta=0.127$). (a) Probability of emission at all three samples. (b) The 95\% prevalence limit for the published revisit schedule (thick) and one cadence per target (thin). At $q=0.30$ and $\tau_{\rm c}=10$ min, the limits are 25.4 and 28.6\%, respectively. The horizontal gray dashed line marks the scalar duty-cycle limit of 8.90\% at $q=0.30$. (c) The same limit across $q$ and $\tau_{\rm c}$ for the published schedule. Gray regions admit all prevalences. Hatching marks correlation times shorter than the five-minute scan length, where switching within a scan can affect recovery. At $q=0.3$, the dashed and dotted blue curves in (b) use measured A-scan starts for 996 cadences and nominal starts for the remaining 17. The dashed curve samples the emission state at each start, and the dotted curve requires emission throughout each five-minute A scan.\\
{Alt text: Three panels show how the probability of emission and the upper limits on prevalence change with correlation time. The limits for the published schedule reach a minimum at intermediate times.}}
\label{fig:priceanchor}
\end{figure*}

The actual observing schedule, however, includes repeat visits for some targets. Of the 882 labels, 783 have one cadence and 99 have multiple cadences. The adjacent revisits range from 1.27 hr to 581 days, and their median is 6.98 days. Assuming that a transmitter survives throughout the schedule, let $p_i(q,\tau_{\rm c})$ be the probability that all three samples are ON in at least one cadence for target $i$. We obtain this probability by propagating the CTMC through the observing times, including the correlations between cadences. Since the detection probability for target $i$ is $f\eta p_i$ and the targets are independent, the survey-wide zero-detection probability is given by
\begin{equation}
 P_0(f)=\prod_{i=1}^{882}[1-f\eta p_i(q,\tau_{\rm c})].
 \label{eq:irregular}
\end{equation}
Here, the recovery factor $\eta$ is applied once per target after we combine its temporal detection opportunities.

Dividing the persistent-transmitter limit in Equation~\eqref{eq:267} by a duty cycle of $q=0.30$ gives a 95\% upper limit of 8.90\%. This is also the long-correlation limit of Equation~\eqref{eq:irregular}, because $p_i\to q$ when the emission state persists across the full schedule. For the same ON fraction and a correlation time of ten minutes, we apply the three-ON requirement to one nominal ABACAD visit per target and find an upper limit of 28.6\%. Using the same nominal A-scan starts and including the published revisits, we obtain an upper limit of 25.4\% (Figure~\ref{fig:priceanchor}(b)). This is 2.9 times the scalar duty-cycle limit. The ratio is independent of the adopted recovery efficiency when we use the same $\eta$ in both cases, since both null probabilities depend on $f$ and $\eta$ through their product $f\eta$.

The limit reaches a minimum of 8.29\% near $\tau_{\rm c}=1.5$ days in Figure~\ref{fig:priceanchor}(b,c). At this correlation time, an emitter that is ON at the first A sample generally stays ON through the other two, while a later visit can find a transmitter that was previously OFF. As the correlation time increases further, successive visits increasingly sample the same state and the limit approaches the scalar duty-cycle result.

We also used the A-scan start times recorded in the Breakthrough Listen Open Data Archive \citep{Lebofsky2019}. We recovered all three A-scan starts for 996 cadences and retained the nominal starts for the remaining 17 (Appendix~\ref{app:scan-starts}). For $q=0.3$ and $\tau_{\rm c}=10$ minutes, point sampling at these times gives an upper limit of 28.7\%. The minimum is 8.30\% at $\tau_{\rm c}=1.61$ days. If emission must persist throughout each five-minute A scan, the limit at $\tau_{\rm c}=10$ minutes becomes 49.9\%. Signal injections are needed to calibrate the recovery for sources that emit during only a part of a scan.

\subsection{Finite activity-window lifetimes}\label{sec:births}

In Figure~\ref{fig:priceanchor}, we assumed that each activity window lasts throughout the observing schedule. Even in this case, the GBT can miss a transmitter if it is OFF when the telescope points at the star. We now consider what happens if the activity itself ends during the observations. For example, suppose that a transmitter emits intermittently from 08:00 to 09:00 and that the GBT observes the star at 08:45, 08:55 and 09:05. The signal can be present at the first two samples, but the activity has ended by the third. This visit therefore fails the requirement that the signal be present in all three A scans.

For each target $i$, we first assume that the window outlives the schedule and calculate the probability $h_{ij}$ that visit $j$ is the first with three ON samples (Appendix~\ref{app:first-success}). A window present at the first observation of this target must also survive until the third A sample of visit $j$. In the nominal ABACAD cadence, five-minute target and reference scans alternate, so the three A scans start at offsets of 0, 10 and 20 minutes from the visit start time $t_{ij}$. The time from the first observation at $t_{i1}$ to the third A sample of visit $j$ is therefore $\Delta t_{ij}=t_{ij}-t_{i1}+20\,\mathrm{min}$. Since the window lifetime is independent of the ON and OFF history, we multiply $h_{ij}$ by the probability $G(\Delta t_{ij})$ that the window survives for this interval. Summing over the $n_i$ visits gives the probability that the signal satisfies the three-ON requirement at least once,
\begin{equation}
p_i^{\rm surv}=\sum_{j=1}^{n_i}h_{ij}G(\Delta t_{ij}).
\label{eq:firsthit}
\end{equation}
For windows that outlive the schedule, $G\simeq1$ and $p_i^{\rm surv}$ reduces to $p_i$.

Let $f$ be the fraction of stars hosting an eligible activity window at their first observation. This includes stars whose transmitters are temporarily OFF. We follow only these initial windows. A window that forms after the first observation does not enter this prevalence calculation. With recovery probability $\eta$, the probability of detecting a signal from target $i$ in Equation~\eqref{eq:irregular} is then $f\eta p_i^{\rm surv}$. For the 882 GBT targets, we use the nominal scan starts and the published revisits, with $q=0.30$, $\tau_{\rm c}=10$ minutes and $\eta=0.127$. We find a one-sided 95\% upper limit of 25.4\% on $f$ for windows that outlive the schedule. For a mean window lifetime of one hour, the upper limit rises to 35.5--42.3\% across the four lifetime distributions. A window can end before the third sample or before the telescope returns, so the same null result allows more stars to have hosted an activity window when they were first observed.

\section{Lifetime inference from simulated repeat detections}\label{sec:ident}

In Section~\ref{sec:temporal}, we showed that two-epoch counts can be identical for different lifetime and emission models when the lifetime distribution is unrestricted. The conditional middle-visit probability isolates the emission process under the assumptions of Section~\ref{sec:three-epoch-identity}. In this section, we use simulated surveys in order to examine how much this matters when the number of detections is finite. The question is as follows. When neither the ON fraction nor the correlation time is known, what do we learn about the lifetime if we observe each target three times, compared with two visits at the same observing budget? We answer this question at three levels, namely the mean lifetime, the direction of the hazard, and the lifetime law itself.

First, we examine how the constraints on the mean lifetime and the choice among four lifetime laws depend on prior information about emission when we use two-epoch pair counts (Section~\ref{sec:synthetic_results}). Next, we compare three-epoch and two-epoch histories at the same budget (Section~\ref{sec:three-epoch}) and consider the direction of the hazard (Section~\ref{sec:hazard-direction}). Finally, we examine the allocation of revisits at a fixed observing budget (Section~\ref{sec:fixed-budget}).

\subsection{Simulated populations and likelihood}\label{sec:synthetic_setup}

Of the signals detected at the first epoch, how many would we detect again if we observed the same targets one day later? How would this number change if we waited 30 days? A signal may be absent at the second epoch because the activity has ended or because the transmitter is temporarily OFF. We use simulated surveys to examine how well the repeat counts at different lags constrain the mean lifetime and the lifetime law when the ON fraction and the correlation time are unknown.

In Table~\ref{tab:truth}, we summarize the four populations used in the simulations. We adopt an exponential lifetime law, two Weibull laws with $k=0.5$ and $k=2$, and a Lomax law with $\alpha=2.5$. For each population, we specify the mean lifetime $\mu$, the ON fraction $q$ and the correlation time $\tau_{\rm c}$ as defined in Section~\ref{sec:temporal}.

We denote by $\lambda_\star$ the mean number of activity windows present per target at a given time. For example, if two communication campaigns with different spacecraft overlap, both windows are present even when both transmitters are OFF.

We assume that windows form according to a stationary Poisson process at rate $\Gamma_0$ per target. The number of windows present is then Poisson with mean $\lambda_\star=\Gamma_0\mu$ (Section~\ref{sec:observable}), so we set $\Gamma_0=\lambda_\star/\mu$ for each population. We assume independent targets and windows, with the lifetime of each window independent of its ON and OFF history. We also assume complete recovery of signals satisfying the detection criteria and perfect association of detections of the same window across epochs.

\begin{table*}
\caption{Populations used to generate the simulated surveys\label{tab:truth}}
\centering
\begin{tabular}{lccccc}
\toprule
Scenario & Lifetime law & $\lambda_\star$ & $\mu$ (days) & $q$ & $\tau_{\rm c}$ (days) \\
\midrule
Short exponential & Exponential & 0.08 & 1 & 0.20 & $1/24$\\
{Mid stretched tail} & Weibull $k=0.5$ & 0.16 & 30 & 0.30 & 1\\
{Long sharp cutoff} & Weibull $k=2$ & 0.24 & 365 & 0.50 & 30\\
{Long power-law tail} & Lomax $\alpha=2.5$ & 0.12 & 180 & 0.40 & 180\\
\bottomrule
\end{tabular}
\par\smallskip\begin{minipage}{\textwidth}\small Each panel contains 882 targets. The two-lag design uses 1 and 30 days; the five-lag design uses 1 hr, 1, 30, 180, and 365 days. Each lag panel observes the same targets at two epochs. Targets in different panels are disjoint; the final design adds an independent panel on the Price schedule.\end{minipage}
\end{table*}

We divide the targets into disjoint panels. Each panel contains $N_\star=882$ targets, matching the number of target labels in the GBT L-band survey.

We observe each target in the snapshot panel once. If $M$ windows are present at a target, each has probability $q$ of being ON, so that we expect to detect $Mq$ windows. Averaging over $M$ gives $\lambda_\star q$ detections per target. The expected count for the snapshot panel is therefore
\begin{equation}
\Lambda_0=N_\star\lambda_\star q.
\label{eq:synsnap}
\end{equation}
For the exponential population in Table~\ref{tab:truth}, we expect $882\times0.08\times0.20\simeq14.1$ detections. At fixed $q$, doubling the formation rate and halving the mean lifetime gives the same expected count because the product $\Gamma_0\mu$ is unchanged. Thus, a snapshot constrains only $\lambda_\star q$ and cannot determine either the mean lifetime or the shape of the lifetime distribution.

For each lag $\Delta_b$, we observe a separate panel twice. At the first epoch, we again expect $\Lambda_0$ detections. To contribute a pair, a window detected at this epoch must survive another $\Delta_b$ and be ON again at the second epoch.

The survival probability depends on how much of the lifetime remains at the first observation. Suppose, for example, that every window lasts 10 days. In a stationary population, the age of a window present at the first observation is then uniformly distributed between 0 and 10 days. Only windows observed during their first 7 days survive another 3 days, so that $G(3\,{\rm d})=0.7$ (Equation~\eqref{eq:residual}).

For a transmitter that was ON at the first epoch, the conditional probability of being ON again after $\Delta_b$ is $p_{11}(\Delta_b)$. Since survival and emission are independent, we multiply these two probabilities to obtain the re-detection probability $\rho(\Delta_b)$ in Equation~\eqref{eq:redetect}. The expected number of associated pairs is therefore
\begin{equation}
\begin{aligned}
\Lambda_{\Delta_b}
 &=\Lambda_0\,\rho(\Delta_b)\\
 &=\Lambda_0\,G(\Delta_b)p_{11}(\Delta_b)\\
 &=N_\star\lambda_\star G(\Delta_b)J_{\rm on}(\Delta_b),
\end{aligned}
\label{eq:synlag}
\end{equation}
where $J_{\rm on}(\Delta_b)=q\,p_{11}(\Delta_b)$ is the probability of emission at both epochs. The lifetime law determines how $G$ decreases with lag. However, as the lag increases, $p_{11}$ also falls toward $q$ on the timescale $\tau_{\rm c}$. We therefore need to separate these two effects to infer the lifetime law from the decline in the pair counts.

For a further panel, we adopt the observing schedule of \citet{Price2020}. Here, we count a window if it is ON at all three A samples in at least one visit. The number and spacing of visits vary from target to target. For a window present at the first observation of target $i$, the probability of satisfying this requirement is $p_i^{\rm surv}=\sum_{j=1}^{n_i}h_{ij}G(\Delta t_{ij})$ (Equation~\eqref{eq:firsthit}). Assuming that the window outlives the schedule, $h_{ij}$ is the probability that visit $j$ is the first with three ON samples. The factor $G(\Delta t_{ij})$ accounts for survival up to the third A sample of that visit. Thus, a window detected on several visits contributes only once to the count.

Since there are on average $\lambda_\star$ windows at the first observation of target $i$, we expect $\lambda_\star p_i^{\rm surv}$ detections from this target. Summing over the targets gives
\begin{equation}
\Lambda_{\rm P}=\lambda_\star\sum_{i=1}^{N_\star}p_i^{\rm surv}.
\label{eq:synprice}
\end{equation}
This panel follows only windows present at the first observation of each target. The full detection histories in Appendix~\ref{app:history} also include windows that form between visits. We simulate the Price panel independently of the actual GBT null result in Section~\ref{sec:price}.

We use the mean counts in Equations~\eqref{eq:synsnap}--\eqref{eq:synprice} to generate the simulated data. At each target, the number of windows is Poisson with mean $\lambda_\star$. If each window independently meets the detection criterion with probability $p$, the number of detected windows is also Poisson, with mean $\lambda_\star p$. Summing over independent targets gives a Poisson count for each panel. Thus, the probability of obtaining a count $K_r$ in panel $r$ with mean $\Lambda_r$ is
\begin{equation*}
P(K_r\mid\Lambda_r)=\frac{e^{-\Lambda_r}\Lambda_r^{K_r}}{K_r!}.
\end{equation*}
Since the panels do not share targets, we multiply these probabilities over the set of panels $\mathcal{P}$ in the observing design. The joint log likelihood is then
\begin{equation}
\ln\mathcal{L}=\sum_{r\in\mathcal{P}}
[K_r\ln\Lambda_r-\Lambda_r-\ln\Gamma(K_r+1)],
\label{eq:synlike}
\end{equation}
where $\Gamma(K_r+1)=K_r!$.

We keep a separate count for each lag in Equation~\eqref{eq:synlike}. For example, nine pairs at 1 day and one at 30 days give the same total as five pairs at each lag. Summing over the lags would discard the information that the pair count decreases with lag in the first case and stays the same in the second.

For each lifetime law, we integrate the likelihood over the parameter priors to obtain the evidence. Since we assign prior probability $1/4$ to each law, the posterior probabilities of the four laws are proportional to their respective evidences. We use these probabilities as weights when calculating the model-averaged credible intervals. Our baseline prior is log-uniform in $\lambda_\star$, $\mu$ and $\tau_{\rm c}$, and uniform in $q$. We also consider a wide prior, which allows wider ranges of $\lambda_\star$ and $q$ (Appendix~\ref{app:priors}).

We use at least 512 realizations per condition in the main comparisons. For the comparison of matched two- and three-epoch histories near the identification threshold, we use 30,000 independent realizations per design and survey size for the long-lived Weibull $k=2$ population (Section~\ref{sec:three-epoch}). We count a realization as a success if the posterior probability of the generating law is at least 0.9. A design meets our identification criterion if at least 80\% of realizations succeed. This test selects among four lifetime laws with fixed shape parameters. A quantity which depends less on the assumed families is the direction of the hazard, which we examine with a free Weibull shape in Section~\ref{sec:hazard-direction}. We vary the survey size by multiplying the number of targets in each panel by a factor $s$ and measure the observing cost by the number of target-epoch measurements. Appendix~\ref{app:numerical-validation} gives the expected counts and describes the numerical integration and its checks.

We use the abundances in Table~\ref{tab:truth} to determine how many repeat detections are needed to identify the lifetime law. For a fixed observing schedule, lifetime distribution, emission model and recovery, the expected counts scale as $N_\star\lambda_\star$. To compare the Poisson populations with the GBT null result, we apply $\eta=0.127$ once to each initially present window that satisfies the three-ON requirement on at least one visit. The expected counts $\eta\Lambda_{\rm P}$ are 1.4, 5.6, 13.6 and 5.4 in the order of Table~\ref{tab:truth}. For the last three populations, the probability $\exp(-\eta\Lambda_{\rm P})$ of zero detections is below 0.05 even when we count only the initial windows. In Section~\ref{sec:observingbaseline}, we calculate how many targets are needed to obtain the required number of pairs at abundances consistent with the GBT limit.

\subsection{Mean lifetime and lifetime law from two epochs}\label{sec:synthetic_results}\label{sec:ident_conditions}

\begin{figure*}[!tp]
\centering
\includegraphics[width=0.53\textwidth]{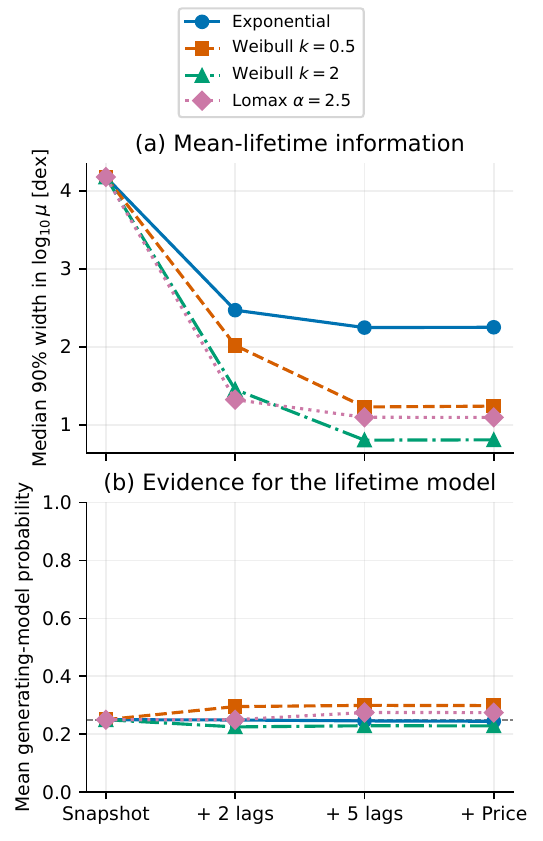}
\caption{Lifetime inference across 512 simulations per scenario, with 882 targets per panel. (a) Median width of the 90\% credible interval for $\log_{10}\mu$. (b) Mean posterior probability of the generating law ($\pm1.96$ Monte Carlo standard errors). The last design adds a panel following the schedule of \citet{Price2020}.\\
{Alt text: Two panels show that additional lags narrow the lifetime intervals while the model probabilities stay near one quarter.}}
\label{fig:ident}
\end{figure*}

How well can we constrain the mean lifetime and distinguish the lifetime laws from the number of associated pairs at different lags? We compare the four observing designs shown in Figure~\ref{fig:ident}. We start with a snapshot of 882 targets. We then add two panels, observing the same targets twice within each panel, one day apart in one panel and 30 days apart in the other. Next, we add three more panels with lags of 1 hour, 180 days and 365 days. Finally, we include a panel observed on the schedule of \citet{Price2020}. Each panel contains a different set of 882 targets. Thus, the four designs comprise one, three, six and seven panels, respectively.

The mean lifetimes of the four populations in Table~\ref{tab:truth} are 1, 30, 365 and 180 days, respectively. For each population, one of the five lags therefore coincides with the mean lifetime $\mu$ used to generate the data. Figure~\ref{fig:lag}(b) shows that the four lifetime laws give appreciably different survival probabilities $G(\Delta)$ at $\Delta\sim\mu$. Thus, for all four populations, we sample the range of lags in which the lifetime laws are easier to distinguish.

As we can see from Figure~\ref{fig:ident}(a), the posterior interval for the mean lifetime becomes narrower as we add lag panels. In the seven-panel design, the median widths of the 90\% lifetime intervals are 0.806 dex for the long-lived Weibull $k=2$ scenario and 1.095 dex for the Lomax $\alpha=2.5$ scenario, which correspond to multiplicative spans of 6.40 and 12.44, respectively. On the other hand, the short exponential population yields only 6.69 expected pairs at 1 hour and 1.04 at 1 day, and the recurrences are negligible at later lags.

At this sample size, the pair counts give little information about which of the four laws generated the data. In Figure~\ref{fig:ident}(b), the seven-panel design assigns a mean posterior probability of only $0.262\pm0.002$ (Monte Carlo standard error) to the generating lifetime law, averaged across the four scenarios. The prior probability is 0.25, and none of the 512 realizations in any scenario reaches 0.9. This is because competing laws can reproduce similar counts by adjusting the lifetime and intermittency parameters, and we show an example of this compensation in Appendix~\ref{app:compensation}. In other words, the equivalence of Section~\ref{sec:twoclocks} appears in a finite sample as a compensation between the lifetime law and the emission parameters. The evidence also remains weak when we change the priors, although the preferred family can change (Appendix~\ref{app:priors}).

Next, we examine whether a larger survey removes this ambiguity. We assign $N_\star=882s$ targets to the snapshot panel and to each of the five lag panels, and we either infer both $q$ and $\tau_{\rm c}$, fix $q$, or fix both parameters at their generating values. In the case of the long-lived Weibull $k=2$ population at $s=30$ under the baseline prior, the generating law reaches a posterior probability of 0.9 in 34.3\% of realizations when we infer both emission parameters. This fraction increases to 78.8\% when we fix $q$ and to 85.4\% when we fix both parameters. Thus, the criterion is first met at $s=30$ if both parameters are known and at $s=100$ if only $q$ is known, while the success fraction with both inferred is 75.0\% even at $s=100$ (Appendix~\ref{app:external}). None of the other three populations meets the criterion by $s=100$, even when both emission parameters are known. Among the four families, only Weibull $k=2$ can give a log-concave recurrence curve, which cannot be produced by the switching factor, while the other three give log-convex curves (Section~\ref{sec:twoclocks}).

Furthermore, the result with both parameters inferred depends on the prior on the ON fraction. If we use the wide prior, the success fraction of the long-lived Weibull $k=2$ population at $s=100$ decreases from 75.0\% to zero. This is because an exponential law with $q=0.668$ closely matches the generating counts, and this alternative is excluded under the baseline prior only by its bound of $q\leq0.60$ (Appendix~\ref{app:priors}). For this population, the upper bound on $q$ therefore affects how well the five-lag pair counts distinguish the two laws.

In these simulations, pair counts constrain the mean lifetime even when several laws fit the data. The ability to distinguish the laws depends on the sampled lags, the survey size and the prior information on emission. In Section~\ref{sec:three-epoch}, we compare full detection histories at two and three epochs with both emission parameters inferred.

\subsection{Three-epoch histories at the same observing budget}
\label{sec:three-epoch}

For the three-epoch simulations, we divide the targets into four disjoint panels of $808s$ targets each. We observe each panel at $(0,\Delta_j,\Delta_{j+1})$, taking adjacent values from the set of five lags. For comparison, we consider a two-epoch design with the same 12 epoch pairs (nine distinct separations), in which each pair of epochs is observed in its own panel of $404s$ targets. Thus, both designs use $9696s$ target-epoch measurements. Both designs record detections and missed visits for each source and fit the emission parameters $q$ and $\tau_{\rm c}$. As in Section~\ref{sec:synthetic_setup}, we assume point samples, complete recovery and perfect association of detections belonging to the same window.

\begin{figure*}[!tp]
\centering
\includegraphics[width=0.9\textwidth]{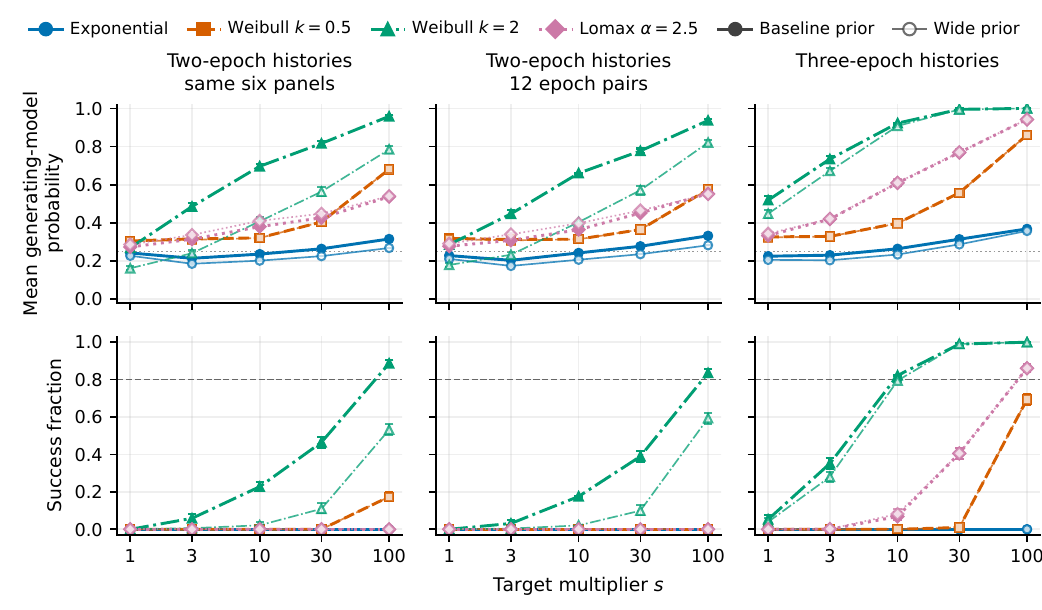}
\caption{Lifetime-law identification from detection histories. The left column uses one snapshot and five two-epoch panels. The center (two visits) and right (three visits) use the same 12 epoch pairs and the same budget of $9696s$ target-epochs. Top, mean posterior probability of the generating law ($\pm1.96$ Monte Carlo standard errors). Bottom, fraction reaching 0.9 (95\% Wilson intervals). For the long-lived Weibull $k=2$ population at $s=10$, the center and right columns use 30,000 realizations per design. The dashed line marks the 80\% criterion.\\
{Alt text: At ten times the reference sample size, three visits identify the long-lived Weibull law in 82.2\% of surveys under the baseline prior and 79.5\% under the wide prior. The corresponding two-visit fractions are 17.5\% and 2.1\%.}}
\label{fig:three-epoch-designs}

\end{figure*}

At $s=10$, each design uses 96,960 target-epoch measurements. Under the baseline prior, the posterior probability of the long-lived Weibull $k=2$ law reaches at least 0.9 in 82.20\% of three-epoch surveys and 17.53\% of matched two-epoch surveys (Figure~\ref{fig:three-epoch-designs}, lower center and right panels). Under the wide prior the corresponding fractions are 79.48\% and 2.07\%. The three-epoch design therefore meets the 80\% criterion only under the baseline prior at this budget. Its 95\% Wilson intervals are 81.76--82.63\% and 79.02--79.93\% under the baseline and wide priors, respectively.

Two effects contribute to the advantage of the three-epoch design. Each epoch pair in a triple samples twice as many targets as the corresponding pair in the two-epoch design. The triples also record whether a source seen at both ends was detected in the middle, which constrains intermittency through Equation~\eqref{eq:bridge}. The first effect alone does not explain the difference. At $s=30$, the matched two-epoch design has 1.5 times as many targets per epoch pair as the triples at $s=10$, yet its success fraction under the baseline prior is only 39.0\%. It reaches 83.6\% at $s=100$, at ten times the cost of the $s=10$ triples. At $s=100$ the two-epoch success fraction falls to 59.4\% under the wide prior, while all three-epoch realizations succeed under both priors (Appendix~\ref{app:three-epoch}).

\begin{figure*}[!tp]
\centering
\includegraphics[width=0.87\textwidth]{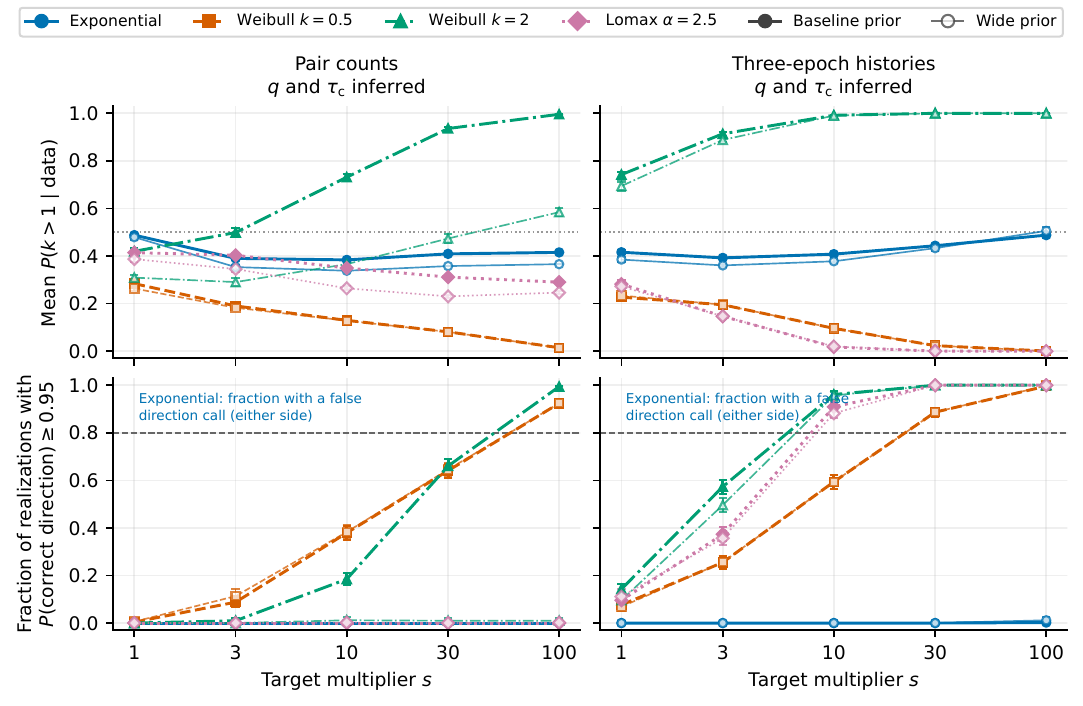}
\caption{Weibull hazard direction from pair counts (left) and three-epoch histories (right). Top, mean posterior probability of increasing hazard ($k>1$). Bottom, fraction assigning at least 0.95 probability to the correct direction (either direction counts as a false call for exponential lifetimes). Bars give 95\% Monte Carlo (top) and Wilson (bottom) intervals.\\
{Alt text: Four panels compare inference of the hazard direction. The three epoch curves reach the threshold at smaller samples for both Weibull populations.}}
\label{fig:hazard}
\end{figure*}

In Table~\ref{tab:pair-vs-triples}, we compare the triples with the five-lag pair counts of Section~\ref{sec:synthetic_results}. Of the two populations with a decreasing hazard, the long-lived Lomax population is identified in 86.1\% of the three-epoch surveys at $s=100$, although it is never identified from the pair counts when the emission parameters are inferred. The stretched Weibull population reaches 69.4\% and stays below the criterion. For the short exponential population, few sources are detected again at lags longer than a day, and the law is not identified by any design. Note that, at almost the same observing cost, the triples with both emission parameters inferred perform as well as or better than the pair counts with both parameters known. The identification rates under both priors and the comparison with the best-fitting alternative laws are given in Appendices~\ref{app:three-epoch} and~\ref{app:model-separation}.

\begin{table*}[!t]
\caption{Success fractions (percent) under the baseline prior for five-lag pair counts, with $q$ and $\tau_{\rm c}$ inferred or fixed, and for three-epoch histories with both inferred.}
\label{tab:pair-vs-triples}
\centering
\vspace{0.6em}
\begin{tabular}{llccc}
\toprule
Population & $s$ & Pair counts, inferred & Pair counts, fixed & Triples, inferred\\
\midrule
Long-lived Weibull $k=2$ & 10 & 12.9 & 42.8 & 82.2\\
 & 30 & 34.3 & 85.4 & 99.0\\
 & 100 & 75.0 & 100 & 100\\
Long-lived Lomax & 100 & 0 & 8.6 & 86.1\\
Stretched Weibull & 100 & 1.4 & 68.8 & 69.4\\
\bottomrule
\end{tabular}
\end{table*}

The benchmark abundance of $\lambda_\star=0.24$ windows per target exceeds the GBT limit for this population. At the 95\% upper limit based on windows present at the first observation, $\lambda_{\star,95}^{(0)}\simeq0.05271$, we can match the expected counts by increasing the number of targets by a factor of 4.55338 (Section~\ref{sec:observingbaseline}). We fitted the same simulated counts at the benchmark abundance and at the GBT limit, scaling the panel sizes and keeping the prior bounds fixed. For each design and prior, exactly the same realizations reached the 0.9 threshold. The posterior probabilities themselves can change (Appendix~\ref{app:abundance}).

These results also depend on recovery. If a common recovery efficiency of 0.5 is included in the fit, the long-lived Weibull $k=2$ population meets the criterion under the baseline prior at $s=100$ and falls short at $s=10$. At an efficiency of 0.127, it does not meet the criterion at $s=100$ even when the efficiency is known (Section~\ref{sec:observingbaseline}). If the efficiency varies from window to window and we fit unit recovery, another law reaches a posterior probability of 0.9 in 99\% of realizations at $s=10$ (Appendix~\ref{app:robustness}). We discuss the departures from the Markov emission model in Section~\ref{sec:scope}.

Finally, the gain is smaller when the emission changes little over the sampled lags. In the controlled population of Appendix~\ref{app:controlled} (Weibull $k=2$, $\mu=30$ days and $\tau_{\rm c}=300$ days), the correlation time is longer than all the lags. In this case, the smallest tested budgets meeting the criterion are 19,392 target-epoch measurements for the triples, 29,088 for full two-epoch histories at the same separations and 58,212 for pair counts (Appendix~\ref{app:three-epoch}).

\subsection{Direction of the hazard}\label{sec:hazard-direction}

Even if the lifetime law is not identified, we can ask whether the termination rate of the population increases or decreases as the windows age. In order to examine this, we fit a Weibull law with free shape $k$ to the same simulated data, and we assign a direction when either $k>1$ or $k<1$ has a posterior probability of at least 0.95 (Appendix~\ref{app:three-epoch}).

As we can see from Figure~\ref{fig:hazard}, with three epochs, at least 80\% of surveys recover the correct direction at $s=10$ for the long-lived Weibull $k=2$ and Lomax populations and at $s=30$ for the stretched Weibull population, under both priors. With pair counts, the fraction of correct directions reaches 80\% only at $s=100$ for the two Weibull populations, and for $k=2$ it does so only under the baseline prior. On the other hand, the Lomax population does not reach this threshold with pair counts. In the case of the exponential population, whose hazard is constant, a confident direction is obtained in at most 1.2\% of realizations. In particular, for the Lomax population, the declining hazard is measured at $s=10$, while the identification of the law itself requires $s=100$ (Section~\ref{sec:three-epoch}). A declining hazard is one prediction of the power-law longevity model discussed by Balbi and Grimaldi (\yearcite{BalbiGrimaldi2024}).

Note that the two directions do not have the same meaning. A falling rate does not by itself show that individual windows become more durable as they age, because a mixture of constant-hazard populations with different mean lifetimes also gives a falling rate, and the Lomax law is exactly a gamma mixture of exponential lifetimes. In addition, intermittent emission appears in two-epoch counts as such a mixture (population B in Section~\ref{sec:twoclocks}), and a misspecified emission model can also give a falling rate (Section~\ref{sec:scope}). On the other hand, a mixture of populations with constant hazards cannot produce a rising rate. We should also note that the Weibull fit is misspecified for the Lomax population. Although its hazard direction is well measured with three epochs, the coverage of the mean-lifetime interval is only 0.50 at $s=100$.

\subsection{Revisit allocation at a fixed observing budget}
\label{sec:fixed-budget}

\begin{figure*}
\centering
\includegraphics[width=0.98\textwidth]{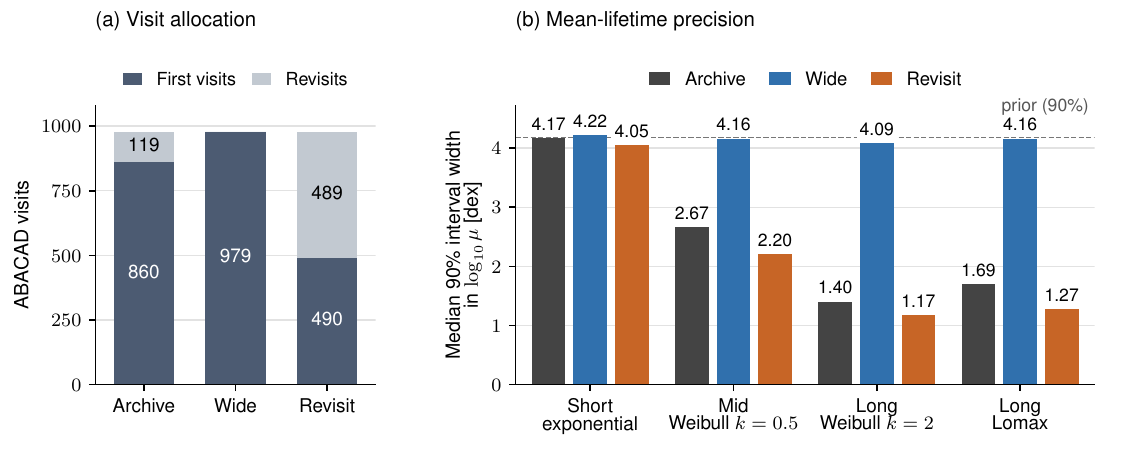}
\caption{(a) First visits and revisits at a fixed budget of 979 ABACAD visits (489.5 nominal hr). (b) Median width of the model-averaged 90\% credible interval for $\log_{10}\mu$ across 512 simulations per population and design under the baseline prior. The dashed line gives the width of the equal-tail 90\% interval under the baseline prior.\\
{Alt text: Two panels compare the allocation of visits and the width of lifetime intervals. Revisits narrow the intervals most for the two long lived populations.}}
\label{fig:fixed-budget}
\end{figure*}

Finally, we consider the allocation of revisits at a fixed nominal budget. The archive reconciliation recovers all six scans for 979 ABACAD visits of the GBT L-band survey \citep{Price2020}. Figure~\ref{fig:fixed-budget}(a) compares three allocations of the same 489.5 hr, allowing 30 nominal minutes per visit including the three reference scans. The Archive allocation contains the 860 first visits and 119 revisits in the observed schedule. Wide assigns all 979 visits to different targets. Revisit observes 489 targets twice and one target once, with revisit gaps drawn from consecutive visits in the archive. These allocations allow us to compare what we learn from repeat detections with the larger number of targets covered in a survey optimized for discovery \citep{Houston2021}.

We use the benchmark abundances in Table~\ref{tab:truth} to isolate the effect of the allocation. The resulting interval widths are conditional on these abundances and on complete recovery. Each visit requires the same window to be present and ON at all three A samples, and we assume complete conditional recovery and perfect association. The likelihood uses exclusive detection histories for each target, including births under stationary formation (Appendix~\ref{app:history}), and the schedules are constructed as described in Appendix~\ref{app:fixed-budget-timing}.

Under the baseline prior, Figure~\ref{fig:fixed-budget}(b) gives the median width of the model-averaged, equal-tail 90\% interval in $\log_{10}\mu$ over 512 realizations per condition. In the Wide allocation, the widths are 4.09--4.22 dex for the four populations, while the equal-tail 90\% interval of the baseline prior spans 4.18 dex. Thus, the single-visit allocation is dominated by the prior, although it contains information from the separations between the three A samples within a visit. In the case of the long-lived Weibull $k=2$ scenario, the width decreases to 1.40 dex for Archive and to 1.17 dex for Revisit. The long-lived Lomax and Weibull $k=0.5$ scenarios show the same trend, while the short exponential stays close to the prior width. For the three longer-lived populations, 76--92\% of the improvement from Wide to Revisit is already obtained with the 119 revisits of the Archive allocation, which are 12\% of the visits. On the other hand, the revisits reduce the number of targets. For the long-lived Weibull $k=2$ population, the expected number of distinct detections is 117.44 for Wide, 106.94 for Archive and 75.33 for Revisit. Thus, the Archive allocation loses 9\% of the detections, while the Revisit allocation loses 36\%. Therefore, the preferred allocation depends on whether the aim is discovery or the measurement of lifetimes.

The probability of the generating law stays below 0.9 in every realization of the Archive, Wide and Revisit allocations under both priors. Thus, at this budget, the revisits measure the mean lifetime, while the lifetime law requires the larger three-epoch samples of Section~\ref{sec:three-epoch}. Appendix~\ref{app:fixed-budget-timing} gives the tests at fixed revisit gaps.

\section{Discussion}\label{sec:discussion}

\subsection{The lifetime measured by a repeat survey}

A lifetime $T$ inferred from repeat detections is the lifetime of the activity that gives rise to the signal, and it is not necessarily the lifetime of the civilization which produces it. Radio transmissions from Earth illustrate this distinction. In their inventory of technosignatures emitted by Earth in 2024, \citet{Sheikh2025} classified transmissions directed at celestial targets as intermittent or persistent. Their intermittent sources include planetary radar. They classified deep-space uplinks as persistent, although an observer in any one direction receives them only intermittently. In both cases, a single track lasts hours, tracks toward one direction recur over days to months, and the campaign ends with the apparition or the mission, after months to decades. In our notation, the track pattern determines $q$ and $\tau_{\rm c}$ and the campaign determines $T$, while the transmitting civilization persists throughout. Fan, Wright, and Lazio (\yearcite{Fan2025}) found from Deep Space Network logs that the uplink duty cycle toward the Earth transit zone is about twenty times that averaged over ecliptic latitude. This means that both the ON fraction and the lifetime of such a window depend on the direction of the observer. Thus, for a population of such signals, a days-to-years distribution of $T$ would measure the durations of transmitting projects.

The range of lifetimes which can be measured is set by the sampled lags. As we can see from Figure~\ref{fig:lag}(b), the predictions of the lifetime laws separate around $\Delta\sim\mu$. On the other hand, if we expand the count covariance at short lags, we obtain
\begin{equation*}
\frac{C_N(\Delta)}{C_N(0)}
=1-\frac{\Delta}{\mu}+o(\Delta/\mu)
\qquad (\Delta/\mu\to0),
\end{equation*}
where we have used $S(0)=1$ in Equation~\eqref{eq:covariance}. This means that all lifetime laws with the same mean have the same initial slope. For example, in the case of an exponential population with $\mu=1000$ years, the normalized covariance is still 0.990 after ten years. Thus, for a population whose lifetime is much longer than the observing baseline, repeated observations measure only this slope, and the assumed lifetime family determines how we extrapolate beyond the observed lags.

For such long-lived populations, the information must come from longer baselines or from formation history, spatial propagation, and relic populations \citep{BalbiCirkovic2021,Wright2022,Garrett2026}, because survival and formation history enter together in equation~(\ref{eq:master}) on Galactic timescales \citep{Snaith2014,Snaith2015,Lineweaver2001,GobatHong2016}.

Our treatment connects the population and longevity analyses of Section~\ref{sec:intro} to detection histories, and it is complementary to studies of nondetection intervals and signal-crossing rates \citep{Grimaldi2023,Grimaldi2026}.

\citet{Marcy2026} argued that existing surveys place strong constraints on persistent or frequently repeated beacons directed toward Earth from within 100 light-years. For the GBT survey, we find that even at a fixed ON fraction, the upper limit on transmitter prevalence depends on both the emission correlation time and the lifetime of the activity window (Section~\ref{sec:price}). Using the observing times and detection criteria of each radio survey in Marcy's study, we could constrain the fraction of nearby stars hosting intermittent beacons of a given lifetime.

\subsection{Survey size at the GBT upper limit}\label{sec:observingbaseline}

The benchmark in Section~\ref{sec:three-epoch} has $\lambda_\star=0.24$ windows per target. For the GBT constraint we count only windows present at each target's first observation. For the long-lived Weibull $k=2$ population, Equation~\eqref{eq:synprice} gives $\Lambda_{\rm P}\simeq107.407155$ at unit recovery. We use the unrounded value to calculate $X_0=\sum_i p_i^{\rm surv}=\Lambda_{\rm P}/0.24$. Applying the recovery efficiency $\eta=0.127$ once per qualifying window gives a null probability of $\exp(-\eta\lambda_\star X_0)$ and a 95\% upper limit of
\begin{equation*}
\lambda_{\star,95}^{(0)}=\frac{-\ln(0.05)}{\eta X_0}\simeq 0.05271 .
\end{equation*}
Here $\lambda_\star$ is a Poisson mean, whereas $f$ in Section~\ref{sec:price} is the fraction of targets hosting a transmitter. Under stationary formation, windows that form after the first observation can also contribute to a later visit (Appendix~\ref{app:history}). Including them in the GBT calculation can only increase the expected count at fixed abundance and hence tighten the upper limit.

For a new survey with complete recovery at $\lambda_{\star,95}^{(0)}$, matching the expected counts of the 96,960-measurement benchmark ($s=10$) requires about $4.41\times10^5$ target-epoch measurements. The factor $c=0.24/\lambda_{\star,95}^{(0)}\simeq4.55338$ scales all panel sizes equally. With the prior bounds fixed, the three-epoch design meets the 80\% criterion under the baseline prior alone (Appendix~\ref{app:three-epoch}).

We therefore increased the number of targets in each panel by 10\% at the same separations. At $s=11$ the benchmark cost is 106,656 measurements, corresponding to about $4.86\times10^5$ at the GBT upper limit, or $1.62\times10^5$ targets observed three times each. The three-epoch success fractions are 84.78\% under the baseline prior and 82.51\% under the wide prior. Of the two budgets tested in this comparison, only the larger meets the criterion under both priors. These estimates assume complete recovery in the new survey. A lower abundance requires proportionally more targets to match the expected counts.

For comparison, W{\l}odarczyk-Sroka, Garrett, and Siemion (\yearcite{WlodarczykSroka2020}) counted $2.9\times10^5$ in-beam stars, and \citet{Czech2026} reported more than $1.2\times10^6$ coherent-beam pointings, including repeats. The number of usable targets depends on the transmitter power and the revisit schedule. Modeling the stellar population in earlier Breakthrough Listen pointings gives $6.2\times10^6$ objects out to 25~kpc \citep{Mason2026}. For SKA surveys, the field of view and sensitivity will increase the sample size, while the angular resolution will aid source association \citep{Tremblay2026}.

If each visit independently recovers an ON signal with probability $\epsilon$, the expected numbers of detections shared by two and by three epochs scale as $\epsilon^2$ and $\epsilon^3$, respectively (Section~\ref{sec:scope}). For example, at $\epsilon=0.127$, matching the pair count alone requires about 60 times as many targets, and matching the count detected at all three epochs requires about 490 times as many. Neither factor alone determines the identification probability from the full histories.

\begin{figure*}
\centering
\includegraphics[width=0.9\textwidth]{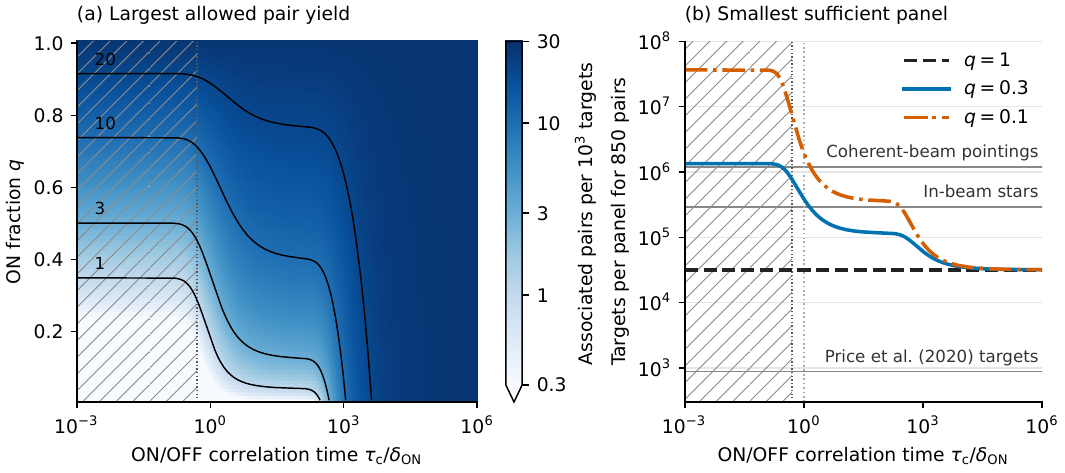}
\caption{Two visits seven days apart, each requiring three ON samples, at the GBT 95\% abundance limit ($\eta=0.127$). For long-lived windows and complete recovery in the new survey, (a) gives the maximum expected pairs per $10^3$ targets and (b) the minimum targets for 850 expected pairs in one panel. Hatching marks correlation times shorter than the five-minute scan length, where switching within a scan can affect recovery.\\
{Alt text: A contour plot shows the allowed pair yield. The target counts in the second panel approach a common floor near thirty two thousand for persistent emission.}}
\label{fig:null-pairs}
\end{figure*}

The required number of targets also depends on the emission. For windows that outlive the GBT survey, the null result gives an upper limit of $\lambda_{\star,95}(q,\tau_{\rm c})=-\ln(0.05)/[\eta\sum_i p_i(q,\tau_{\rm c})]$ on the mean number of windows per target. Consider a survey with two visits per target, the same three-ON requirement and unit recovery. The expected number of pairs per target is at most $\lambda_{\star,95}P_{\rm pair}$, where $P_{\rm pair}$ is the probability that the window passes the three-ON requirement on both visits. Since $P_{\rm pair}\leq p_i$ for every reference target, the upper bound is given by

\begin{equation}
\frac{-\ln 0.05}{\eta N_\star}=\frac{2.996}{0.127\times 882}=0.0267
\label{eq:pair-cap}
\end{equation}

expected associated pairs per target. The yield approaches this bound for persistent emission or when the correlation time is much longer than the revisit gap. In contrast, with seven-day gaps, $q=0.3$ or $0.1$, and $\tau_{\rm c}=10$ minutes, the corresponding yields decrease to $2.2\times10^{-3}$ and $4.3\times10^{-4}$ (Figure~\ref{fig:null-pairs}(a)). As a reference, we take the roughly 850 expected pairs with which the pair counts identify the Weibull $k=2$ law in the controlled population of Appendix~\ref{app:controlled}. To reach this count in a single two-visit panel, we would need at least $3.2\times10^4$ targets for persistent emission, and $3.8\times10^5$ to $2.0\times10^6$ targets in the two intermittent examples (Figure~\ref{fig:null-pairs}(b)). These are lower bounds from the pair yield, because the 850 pairs are the total over five lag panels and the identifiability is determined by the lags and the information in the histories.

Wide-field continuum surveys already observe all of their targets repeatedly. \citet{Croft2026} measured about $2\times10^5$ nearby main-sequence stars in every epoch of the VLA Sky Survey from 2017 to 2026, with a median of three epochs per star, and searched for broadband emission at 2--4~GHz. In our notation, the intermittent transmitter of that search corresponds to $q=\delta$ with $\tau_{\rm c}$ much shorter than the gaps between epochs, and to $\mu$ much longer than the nine-year baseline, where $\delta$ is the fraction of snapshots in which the transmitter is ON. Thus, the termination of a transmitter during the survey is not considered. Note that forced photometry gives a detection or a non-detection for each target at each epoch, but it does not associate individual windows. Therefore, in order to apply our analysis to such data, we need the target-level likelihood mentioned in Section~\ref{sec:observable}.

\subsection{Observing requirements and model assumptions}\label{sec:scope}

When both timescales are unknown, a useful initial choice is to space the lags logarithmically, because the lifetime laws separate around $\Delta\sim\mu$ while the expected number of associated pairs in Equation~\eqref{eq:pairmean} decreases with the lag. When emission is poorly constrained, a third observation gives a direct estimate of the conditional middle-visit probability. Measuring it at several spacings helps separate emission from survival (Section~\ref{sec:three-epoch}). The choice between new targets and revisits depends on whether the aim is discovery, confirmation of a repeat signal, or measurement of lifetimes (Section~\ref{sec:fixed-budget}). For a commensal survey, target-level histories, reliable associations and calibrated joint recovery are required to convert coverage into recurrence. Requiring three ON detections helps to reject interference, but it omits histories with detections at the first and third samples only. As discussed in Section~\ref{sec:price}, those histories supply the emission information in Equation~\eqref{eq:bridge} at the scan spacing. If a $k$-of-$n$ rule is used instead, a false-positive model and a completeness calculation would be required.

Our fits assume two-state Markov emission with common parameters for all windows. In Appendix~\ref{app:robustness}, we test how departures from this assumption affect the choice among the four lifetime laws. For the long-lived Weibull $k=2$ population at $s=10$, the identification fraction is 0.96 when the ON and OFF durations follow Weibull distributions, 0.88 when $q$ and $\tau_{\rm c}$ vary from window to window, and 0.89 for periodic emission with a period of 30 days. On the other hand, the identification of the Lomax law depends on the emission model. Under the same departures, its success fraction at $s=100$ is at most 0.25, and another law reaches a posterior probability of 0.9 in 47 to 97\% of realizations. The long-lived Weibull law therefore meets our identification criterion under these three departures, whereas the Lomax law does not. These tests concern selection among four fixed laws. In Section~\ref{sec:hazard-direction}, we estimate the direction of the hazard separately by fitting a free Weibull shape parameter.

A one-day period gives a different result. Most of the adopted lags are integer multiples of one day, so the visits repeatedly sample the same phase. For the long-lived Weibull $k=2$ population, the Markov fit assigns a posterior probability of at least 0.9 to an incorrect law in nearly every realization at both $s=10$ and $s=100$. Shifting some visits by a few hours would sample other phases, but we have not tested how much this would improve identification. We also assume that emission is independent of window lifetime. If the ON fraction varies with window age, the survival factor need no longer cancel from the middle-visit fraction in Equation~\eqref{eq:middle-general}, and emission and lifetime must be modeled jointly.

For the GBT null result we adopted the pipeline efficiency of \citet{Margot2023} in the searched drift-rate range ($\eta=0.127$). After combining visits, we apply this factor once per eligible target in the prevalence calculation and once per qualifying window in the Poisson calculation. For a three-epoch survey, we can calibrate joint recovery by injecting the same signal into all three visits. Among the injections which are recovered at both endpoints, the fraction recovered on the middle visit gives the conditional recovery probability (Section~\ref{sec:three-epoch-identity}). In such injections, we can vary signal strength, frequency, drift rate, width and interference level while we keep the survey's selection rule \citep{Margot2021,Margot2023,Brzycki2022}. The rate of false associations can also be measured with them. Note that, if recovery trials are independent and each has efficiency $\epsilon$, the expected number of pairs decreases by a factor of $\epsilon^2$, and only a fraction $\epsilon^3$ of signals present and ON at all three epochs are recovered at all three. Therefore, an efficiency measured across the scheduled visits is needed to determine the number of targets for lifetime inference (Section~\ref{sec:three-epoch} and Appendix~\ref{app:robustness}).

Finally, we can also measure the switching and termination of individual signals by dense monitoring of confirmed signals. However, we should note that such a sample is length biased because long-lived signals have more chances to be found, and it is also left truncated because an observed signal has already survived until discovery \citep{Vardi1982,Asgharian2002}.

\section{Conclusions}\label{sec:conclusions}

Under stationary Poisson formation and complete recovery, a population with two-state Markov emission independent of window lifetime has an always-emitting counterpart with a different lifetime distribution. The two populations give the same snapshot and two-epoch count distributions at every lag. A window detected at both ends of a three-visit sequence is present at the middle visit, so the survival factor cancels from the fraction also detected there. With calibrated recovery, measuring this fraction at several spacings constrains the intermittency parameters. The two-epoch recurrence curve then constrains the lifetime distribution. The three-ON selection rule discards the histories with detections at both endpoints and a miss in the middle, which are needed to estimate this fraction.

For the 882 GBT L-band targets, the 95\% upper limit on the prevalence of persistent transmitters is 2.67\% at the adopted recovery efficiency of 0.127. For long-lived transmitters with an ON fraction of 0.30, point sampling at the nominal ten-minute scan spacing gives an upper limit of 25.4\% at a ten-minute emission correlation time. Using measured A-scan starts for 996 cadences and nominal starts for the remaining 17 raises this limit to 28.7\%. With this schedule, requiring uninterrupted emission throughout each of the three five-minute A scans gives 49.9\%. The minimum for point sampling changes little, from 8.29\% near a correlation time of 1.5 days for nominal starts to 8.30\% at 1.61 days when measured starts are included. At this timescale, a transmitter that is ON typically remains ON across the three scans of a visit, and a later visit can still detect a transmitter missed in its OFF state on the first visit.

With complete recovery, $\lambda_\star=0.24$ windows per target and 96,960 target-epoch measurements, three-epoch histories identify the long-lived Weibull $k=2$ law in 82.2\% of simulated surveys under the baseline prior, compared with 17.5\% for matched two-epoch histories. Under the wide prior the three-epoch fraction is 79.5\%, just below the 80\% criterion. At the GBT upper limit for initially present windows, the equivalent budget is about $4.41\times10^5$ measurements. Increasing this budget by 10\% to about $4.86\times10^5$ measurements brings the three-epoch fraction above 80\% under both priors.

In a separate fit with a free Weibull shape parameter, the three-epoch histories also constrain the direction of the hazard under the assumed emission model. For the long-lived Lomax population, this direction is recovered with one tenth of the measurements needed to identify the lifetime law itself. For a separate controlled population, the three-epoch design meets the identification criterion with 19,392 measurements. The smallest tested budgets meeting the same criterion are 29,088 measurements for full two-epoch histories at matched separations and 58,212 for pair counts. At a nominal budget of 489.5 hr and the benchmark Weibull abundance, observing about half as many targets twice narrows the median 90\% interval on $\log_{10}\mu$ from 4.09 to 1.17 dex, compared with a prior width of 4.18 dex.

A survey designed to measure lifetimes should retain detections and missed visits for each matched source and calibrate signal recovery across the visits.

\section*{Funding}
The Yunnan Revitalization Talents Support Plan provided partial support for this work.

\begin{ack}
The author thanks the Breakthrough Listen and Gaia collaborations for making their data products publicly available.

The analysis used Python, NumPy \citep{Harris2020}, SciPy \citep{Virtanen2020}, pandas \citep{McKinney2010}, Matplotlib \citep{Hunter2007}, and Astropy \citep{Astropy2013,Astropy2018,Astropy2022}.

During the preparation of this work, the author used ChatGPT 6.1 Sol and Codex (OpenAI) and Claude Fable 5.1 and 5.2 (Anthropic) to draft and edit the text and to check the manuscript for consistency. Codex also assisted with LaTeX formatting, numerical checks of the matched survey designs and preparation of the corresponding figures. After using these tools, the author reviewed and edited the content as needed and takes full responsibility for the content of the published article.
\end{ack}

\section*{Conflict of interest}
The author declares no known competing financial interests or personal relationships that could have appeared to influence the work reported in this paper.

\section*{Author contributions}
Hayato Shimabukuro contributed to conceptualization, methodology, software, formal analysis, investigation, visualization, writing the original draft, and reviewing and editing the manuscript.

\section*{Data availability}
The GBT L-band observation list is available in supplementary table~1 of \citet{Price2020} at \url{https://seti.berkeley.edu/listen2019/listen2019_tables.pdf} as part of the first Breakthrough Listen public data release \citep{BLData2019}. The scan start times were obtained from the metadata in the Breakthrough Listen Open Data Archive \citep{Lebofsky2019} at \url{https://breakthroughinitiatives.org/opendatasearch}. The simulation code, reconciled cadence scan times, and numerical results underlying the figures are available from the author on reasonable request.

\appendix
\section{Mean lifetime and covariance between two epochs}\label{app:cov-derivation}

\subsection{Mean lifetime}\label{app:mean-lifetime}

A window born at time $b$ with lifetime $T>0$ is present throughout
$b\leq t<b+T$. We write $S(a)=P(T>a)$ for the survival function of a
newly formed window and assume $0<\mu=\mathrm{E}[T]<\infty$.
For a realized lifetime $T$, the indicator $\mathbf{1}(T>a)$ equals
one for an interval of ages of length $T$. At any fixed age $a$, the expectation of this binary indicator is
\begin{equation*}
 \begin{aligned}
 \mathrm{E}[\mathbf{1}(T>a)]
 &=1\cdot P(T>a)+0\cdot P(T\leq a)\\
 &=P(T>a)=S(a).
 \end{aligned}
\end{equation*}
By integrating this over age and averaging over the lifetime distribution, we obtain
\begin{equation*}
 \begin{aligned}
 \mathrm{E}[T]
 &=\mathrm{E}\!\left[\int_0^\infty \mathbf{1}(T>a)\,da\right]\\
 &=\int_0^\infty \mathrm{E}[\mathbf{1}(T>a)]\,da\\
 &=\int_0^\infty P(T>a)\,da=\int_0^\infty S(a)\,da .
 \end{aligned}
\end{equation*}
Here, we can exchange the integral and the expectation because the integrand is nonnegative, and this holds even if the lifetime distribution has discrete components. Thus, we obtain Equation~\eqref{eq:survival}.

\subsection{Covariance between two observation times}\label{app:two-epoch-covariance}

\begin{figure*}[t]
\centering
\includegraphics[width=0.80\textwidth]{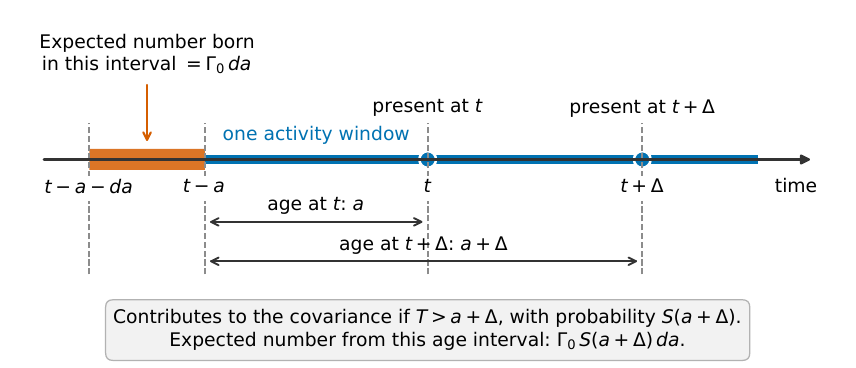}
\caption{A window of age $a$ at the first visit contributes to the covariance of the counts at both visits if its lifetime exceeds $a+\Delta$.\\
{Alt text: The timeline marks possible birth times in orange and a window spanning both visits in blue.}}
\label{fig:pasj-covariance-timeline}
\end{figure*}

Under stationary Poisson formation, the windows present only at the
first visit, only at the second, and at both visits form three
independent Poisson counts \citep{EickMasseyWhitt1993}. Since only the shared count enters both totals, their covariance is equal to the variance of the shared count, which is equal to its mean.

A window born a time $a$ before the first visit spans both visits if
its lifetime exceeds $a+\Delta$ (Figure~\ref{fig:pasj-covariance-timeline}).
Thus, births in an age interval $da$ contribute $\Gamma_0S(a+\Delta)\,da$ shared windows on average. By integrating over the ages at the first visit, we obtain
\begin{equation}
 C_N(\Delta)=\Gamma_0\int_0^\infty S(a+\Delta)\,da
            =\Gamma_0\int_\Delta^\infty S(u)\,du .
 \label{eq:app-cov-kernel}
\end{equation}
For a fixed lifetime $T$, the range of ages that spans both visits has
length $(T-\Delta)_+$. This gives the expectation in
Equation~\eqref{eq:covariance} and $C_N(0)=\Gamma_0\mu$. The right derivative of $C_N$ is $-\Gamma_0 S(\Delta)$, which relates its slope
to the survival probability from birth even at a jump in $S$.

\section{Residual survival and an equivalent persistent population}\label{app:residual-derivation}

\subsection{Residual survival and the four lifetime laws}

For example, a window which lasts 100 years and is first observed at age 80 has 20 years left in which it can be seen again. The age at that first visit is important because a long-lived window can enter a snapshot at
more ages than a short-lived one.

At formation rate $\Gamma_0$, the expected number of windows with ages between $a$ and $a+da$ is $\Gamma_0 S(a)\,da$, while the expected total number of windows present is $\Gamma_0\mu$. Thus, if we choose a window at random among those present at the first visit, the probability density of its age is $f_A(a)=S(a)/\mu$. A window that has
reached age $a$ survives another $\Delta$ with probability
$S(a+\Delta)/S(a)$ when $S(a)>0$. By averaging this probability over the age with the probability density $f_A$, we obtain the survival function of the remaining lifetime,
\begin{equation}
 \begin{aligned}
 G(\Delta)
 &=\int_{S(a)>0}\frac{S(a+\Delta)}{S(a)}\,f_A(a)\,da\\
 &=\frac{1}{\mu}\int_\Delta^\infty S(u)\,du
  =\frac{C_N(\Delta)}{C_N(0)} .
 \end{aligned}
 \label{eq:app-residual-ages}
\end{equation}
If formation began a time $H$ before the first visit, the same average uses only ages up to $H$, with the probability density of the age normalized over that interval.

Table~\ref{tab:residual-laws} gives the four curves in Figure~\ref{fig:lag}(b).
For exponential lifetimes, an observed window has the same remaining-lifetime
distribution as a newly formed one. On the other hand, for the Lomax population, the greater weight of long lifetimes in the snapshot changes the tail exponent from
$-5/2$ to $-3/2$. For fits with a free Weibull shape $k$, the integral
gives $G(\Delta)=\Gamma(1/k,x^k)/\Gamma(1/k)$, where $x=\Delta/\lambda$
and $\Gamma(s,y)$ is the upper incomplete gamma function.

\begin{table}[htbp]
\caption{Survival from birth, $S(\Delta)$, and residual survival,
$G(\Delta)$, for a common mean lifetime $\mu$. In each row
$x=\Delta/\lambda$.}
\label{tab:residual-laws}
\centering
\small
\setlength{\tabcolsep}{3pt}
\begin{tabular}{@{}lccc@{}}
\toprule
Lifetime law & $\lambda/\mu$ & $S(\Delta)$ & $G(\Delta)$\\
\midrule
Exponential & $1$ & $e^{-x}$ & $e^{-x}$\\
Weibull ($k=1/2$) & $1/2$ & $e^{-\sqrt{x}}$ & $(1+\sqrt{x})e^{-\sqrt{x}}$\\
Weibull ($k=2$) & $2/\sqrt{\pi}$ & $e^{-x^2}$ & $\operatorname{erfc}(x)$\\
Lomax ($\alpha=2.5$) & $3/2$ & $(1+x)^{-5/2}$ & $(1+x)^{-3/2}$\\
\bottomrule
\end{tabular}
\end{table}

\subsection{A persistent population with the same two-epoch counts}\label{app:equivalence}

Equation~(\ref{eq:app-residual-ages}) gives the residual survival from the survival function from birth. In this subsection, we use this relation in the opposite direction, and find the survival function of an always-emitting population from the observed re-detection probability.

A source seen once can disappear because its window ends or because
its emission switches OFF. To reproduce the two-epoch counts with always-emitting sources, their residual survival must be equal to the observed re-detection probability $\rho(\Delta)=G(\Delta)p_{11}(\Delta)$. We take emission to be independent of lifetime and assume complete recovery whenever a source is ON. Equation~\eqref{eq:app-cov-kernel} then gives the survival function from birth as $\tilde S=-\tilde\mu\,\rho'_+$. Here, we use the right derivative in order to include lifetime distributions with jumps.

In the case of windows sampled in a snapshot, the initial loss rate due to termination is $1/\mu$ (Appendix~\ref{app:two-epoch-covariance}). In addition, an ON window can also disappear from the detected sample because it switches OFF at rate $r_{\rm off}$. Since each loss has to be attributed to an ending in the always-emitting model, $1/\tilde\mu$ in Equation~\eqref{eq:equivalent-survival} is determined by the sum of the two rates. At a general lag, the two contributions are given by
\begin{equation*}
 -\rho'_+(\Delta)=\frac{S(\Delta)}{\mu}\,p_{11}(\Delta)
           +r_{\rm off}\,G(\Delta)e^{-\Delta/\tau_{\rm c}} .
\end{equation*}
Note that each term is nonnegative, right-continuous and nonincreasing. Since their sum is $1/\mu+r_{\rm off}$ at zero lag and tends to zero at large lags, $\tilde S$ is a survival function. Furthermore, since $\rho$ tends to zero, the integral of $\tilde S$ from $\Delta$ to infinity is $\tilde\mu\,\rho(\Delta)$. This integral is the mean lifetime at zero lag, and, if we divide it by that mean, we obtain the required residual survival at every lag.

The remaining freedom is the formation rate, and we fix it by requiring that both populations have the same mean snapshot count $m=\Gamma_0\mu q$. With this choice, the mean number of shared detections, $m\rho(\Delta)$, and the mean count at either visit alone, $m[1-\rho(\Delta)]$, are also the same. Under stationary Poisson formation, these three counts are independent Poisson variables (Appendix~\ref{app:two-epoch-covariance}), which means that not only the means but also the full joint distributions agree.

Let us go back to the exponential example in Section~\ref{sec:twoclocks}. Because $p_{11}$ consists of two terms, $\rho$ is the sum of two exponential components. One of them has mean $\mu$, and the other decays at rate $1/\mu+1/\tau_{\rm c}$, that is, the sum of the lifetime and switching correlation rates. If we differentiate the recurrence curve, we find that the fraction of long-lived windows at birth is $q\tilde\mu/\mu$. This fraction is one percent for $q=0.1$ and $\tau_{\rm c}=0.1\mu$, and the mean lifetime of the remaining 99\% is $\mu/11$. At the original formation rate, the mean lifetime of the two components together is $\mu/10$.

\section{Derivation of the middle-visit probability}\label{app:middle-visit}

We start from a window which is detected on the first and third visits. Depending on whether we miss or detect it on the middle visit, its history is either $101$ or $111$. A window which ends before the third visit cannot contribute to either history because termination is permanent, and thus the window survives the middle visit in both cases. Therefore, with complete recovery, the difference between the two histories is only the emission state at that visit.

We define $a_i(U)$ as the expected number of windows at target $i$ which are detected at every visit in a set $U$, irrespective of their histories at the other visits. One sample time is given by a point observation, while three target sample times are given by an ABACAD visit. All distinct required times are ordered as $s_1<\cdots<s_L$. At the first of these times, there are $\lambda_\star$ windows on average, and a fraction $G(s_L-s_1)$ of them survives to the last time. In order to be detected at all the required times, a surviving window has to be ON at the first sample and ON again after each interval. Thus, we obtain
\begin{equation}\label{eq:history-all}
 a_i(U)=\lambda_\star G(s_L-s_1)\,q
               \prod_{j=1}^{L-1}p_{11}(s_{j+1}-s_j).
\end{equation}
Here, the first two factors describe how many windows are present initially and what fraction of them survives the interval. The remaining factors are the probability of emission at the first sample and the conditional ON probabilities at successive samples, and the latter are multiplied because the emission process is Markovian. Thus, intermediate samples affect the emission probability, while survival depends only on the times of the first and last required samples. Note that, in this calculation, we assume stationary Poisson formation, emission independent of lifetime, and correct matching of detections to windows. Note also that, if the first required sample comes later in the survey, windows which were born after the survey began can also contribute.

In the case of point samples at $t_1<t_2<t_3$, we denote the expected count at both endpoints by $a_{13}$ and that at all three visits by $a_{123}$. By writing $\Delta_{mn}=t_n-t_m$ in Equation~\eqref{eq:history-all}, we obtain
\begin{equation*}
\begin{aligned}
a_{13} &= \lambda_\star\,G(\Delta_{13})\,q\,p_{11}(\Delta_{13}),\\
a_{123} &= \lambda_\star\,G(\Delta_{13})\,q\,p_{11}(\Delta_{12})\,p_{11}(\Delta_{23}).
\end{aligned}
\end{equation*}
We can see that the abundance $\lambda_\star$, the survival probability $G(\Delta_{13})$ and the initial ON probability $q$ are common to both counts. Thus, these three factors cancel when we take the ratio, and we obtain
\begin{equation*}
\frac{a_{123}}{a_{13}}
=\frac{p_{11}(\Delta_{12})\,p_{11}(\Delta_{23})}{p_{11}(\Delta_{13})},
\end{equation*}
as in Equation~\eqref{eq:bridge}. In the case of any stationary emission process which is independent of lifetime, the two emission probabilities in $a_{13}$ and $a_{123}$ are $J_2$ and $J_3$, respectively. Then, since the common abundance and survival factors cancel in the same way, we obtain Equation~\eqref{eq:middle-general}.

Note that the endpoint probability $p_{11}(\Delta_{13})$ in the denominator includes paths which switch OFF after $t_1$ and return to ON by $t_3$. For the two-state chain, it is written as
\begin{equation*}
\begin{aligned}
p_{11}(\Delta_{13}) &= p_{11}(\Delta_{12})\,p_{11}(\Delta_{23})\\
&\quad +\left[1-p_{11}(\Delta_{12})\right]q\left(1-e^{-\Delta_{23}/\tau_{\rm c}}\right).
\end{aligned}
\end{equation*}
Here, the first term describes the windows which are ON at $t_2$, and the second term describes the windows which are OFF at $t_2$ and ON again at $t_3$. Thus, the ratio $a_{123}/a_{13}$ is the fraction of the first term, and it lies between zero and one.

In the case of equal gaps $g$, the ratio is $p_{11}(g)^2/p_{11}(2g)$, and we can derive its two limits from the decomposition above. First, for $g\ll\tau_{\rm c}$, a window which is ON at $t_1$ is OFF at $t_2$ with probability $1-p_{11}(g)\simeq(1-q)g/\tau_{\rm c}$. Then, the probability that it is ON again at $t_3$ is $q(1-e^{-g/\tau_{\rm c}})\simeq qg/\tau_{\rm c}$. The product of these two probabilities is nothing but the second term above. Thus, with $p_{11}(2g)\simeq1$, we obtain
\begin{equation*}
1-\frac{a_{123}}{a_{13}}\simeq q(1-q)\left(\frac{g}{\tau_{\rm c}}\right)^2,
\end{equation*}
which gives the short-gap correction in Section~\ref{sec:three-epoch-identity}. On the other hand, in the long-gap limit of $g\gg\tau_{\rm c}$, we have $p_{11}\to q$, and thus the ratio tends to $q^2/q=q$. For example, in the case of $q=0.1$, the ratio is 0.999, 0.838, 0.205 and 0.100 for $g/\tau_{\rm c}=0.1$, 1, 3 and 10, respectively.

Next, we assume that recovery trials are independent and that the efficiency at visit $m$ is $\epsilon_m$. In this case, $a_{13}$ and $a_{123}$ are multiplied by $\epsilon_1\epsilon_3$ and $\epsilon_1\epsilon_2\epsilon_3$, respectively, and thus only the middle-visit efficiency $\epsilon_2$ remains in the ratio (Equation~\eqref{eq:middle-recovery}). When each window has its own efficiency $\epsilon$, the weight of the window is proportional to $\epsilon^2$ in $a_{13}$ and to $\epsilon^3$ in $a_{123}$. As a result, we have an effective factor $\mathrm{E}[\epsilon^3]/\mathrm{E}[\epsilon^2]$. This is because the windows which are easier to recover have greater weight when we select the windows detected at both endpoints. For example, if $\epsilon$ is uniformly distributed between zero and one, the factor is $3/4$, although the population mean efficiency is $1/2$.

\section{The likelihood of a detection history}\label{app:history}

In Appendix~\ref{app:middle-visit}, we only considered windows detected at both endpoints, whose histories are $101$ and $111$. In the full likelihood, we also use other histories such as $010$. Such a history can arise when a window is born after the first visit or ends before the last visit. Each detected window belongs to exactly one history. To find the mean $\nu_i(H)$ for detections at exactly the nonempty set of visits $H$, we subtract windows also detected on an additional visit and restore any overlaps by inclusion--exclusion. With $V_i$ being the full set of visits, we obtain
\begin{equation}\label{eq:history-exclusive}
 \nu_i(H)=\sum_{H\subseteq U\subseteq V_i}
                 (-1)^{|U|-|H|}a_i(U).
\end{equation}
At fixed parameters, the counts in these disjoint histories are
independent Poisson variables with these means. For three point observations, the mean counts of the histories $111$ and $101$ are $a_{123}$ and $a_{13}-a_{123}$, respectively, where $a_{13}$ and $a_{123}$ are given in Appendix~\ref{app:middle-visit}. Let $K_{101}$ and $K_{111}$ be the observed counts of these histories. Since the two counts are independent Poisson variables, the number seen in the middle among the $n_{13}=K_{101}+K_{111}$ windows seen at both endpoints follows
\begin{equation}\label{eq:history-binomial}
 K_{111}\mid n_{13}\sim\operatorname{Binomial}
       \left(n_{13},\frac{a_{123}}{a_{13}}\right),\qquad a_{13}>0.
\end{equation}
Thus, the fraction $K_{111}/n_{13}$ estimates the middle-visit probability of Section~\ref{sec:three-epoch-identity}. Note that this estimate requires $K_{101}$. If a survey keeps only the windows detected at every visit, $n_{13}$ is not available. Furthermore, by multiplying the Poisson probabilities over histories and independent targets, we obtain the likelihood used in Sections~\ref{sec:three-epoch}
and~\ref{sec:fixed-budget}. An observable history with zero detections still enters that product, while windows missed at every visit leave no record. Targets with the same schedule and parameters can be pooled
by adding their means.

Even the full histories at one fixed spacing can agree for different lifetimes and switching rates. For example, let us consider two populations with exponential lifetimes, complete recovery and equal gaps $g$. We take $(q,e^{-g/\tau_{\rm c}},e^{-g/\mu})$ to be $(1/2,1/3,3/5)$ in one population and $(1/5,3/8,4/5)$ in the other. Both give $\rho(g)=2/5$, $\rho(2g)=1/5$ and a conditional middle-visit probability of $4/5$. If we choose the formation rates so that the snapshot means are the same, Equation~\eqref{eq:history-exclusive} gives identical means for all seven exclusive histories. Therefore, their joint count distributions agree.

Note that a $111$ window would enter several pair counts from the same three visits, but it is counted only once if we assign it to its full history. However, the subtraction of nearly equal means can lose numerical precision for rare histories. Thus, in the actual calculation, we group windows by the consecutive samples for which they were extant and add the probabilities of all emission paths which are consistent with the observed history, so that every contribution to the sum is nonnegative.

\section{First successful cadence for a finite-lived window}
\label{app:cadence-derivation}

\subsection{Counting a window at its first successful visit}\label{app:first-success}

The GBT detection rule requires the signal to be ON in all three target scans of a visit. We count a window at the first visit on which it meets this rule, even if it meets the rule again later. A window can fail the rule and still be ON at the last sample of the visit. Its state at that sample affects the probability of success on the next visit, particularly for a short gap.

We write $u_j<v_j<w_j$ for the three target sample times of visit $j$ and arrange the $n_i$ visits to target $i$ in chronological order. In the nominal ABACAD cadence the three times are 0, 10 and 20 minutes from the start. The source continues to switch while the telescope observes the reference fields between target scans.

A window seen ON at successive visits may have switched OFF in the intervening gap $\Delta$. Thus, we calculate the probability of each final state for both initial states. By solving the rate equation in Section~\ref{sec:intermittent} for a window which is initially OFF or initially ON, we obtain the transition matrix \citep{Bena2006}
\begin{equation}
 P(\Delta)=
 \begin{pmatrix}
  1-q+qz & q(1-z)\\
  (1-q)(1-z) & q+(1-q)z
 \end{pmatrix},
 \qquad z=e^{-\Delta/\tau_{\rm c}} .
 \label{eq:app-markov-transition}
\end{equation}
Here, the rows and the columns correspond to the initial states and the final states, respectively, and the order is OFF and then ON in both cases. We can see that, at long lags, the probability of finding the window ON tends to $q$ for either initial state.

Note that, if the signal has to be present throughout a scan of duration $d$, an initially ON window passes this requirement with probability $e^{-r_{\rm off}d}$.

First, we consider a window which survives the whole schedule. We introduce the row vector $\boldsymbol a_j$, which gives the joint probabilities that the window has had no successful visit and is OFF or ON at the start of visit $j$. For the first visit, this vector has its stationary values $(1-q,q)$. We also introduce the matrix $B_j$, which describes the paths that meet the three-sample requirement in the same state order as Equation~\eqref{eq:app-markov-transition}. Since both later samples have to be ON for an initially ON state, its only nonzero entry is the ON-to-ON element $p_{11}(v_j-u_j)p_{11}(w_j-v_j)$. On the other hand, the full transition $P(w_j-u_j)$ includes both successful and failed paths. Thus, by subtracting $B_j$, we obtain $F_j=P(w_j-u_j)-B_j$ for the paths on which at least one sample was missed.

With these matrices, the probability $h_{ij}$ that the first success occurs at visit $j$ and the state probabilities for the next visit are given by the recursion
\begin{equation}
 \begin{aligned}
 h_{ij}&=\boldsymbol a_j B_j\boldsymbol 1,\\
 \boldsymbol a_{j+1}&=\boldsymbol a_j F_j P(u_{j+1}-w_j).
 \end{aligned}
 \label{eq:pasj-first-success-recursion}
\end{equation}
In the first line, we multiply by $\boldsymbol 1$ in order to sum over the final states. In the second line, only the failed paths are carried across the gap to the next visit. Since each successful window is counted only once in this way, the sum of the first-success probabilities over visits is $p_i$ in Equation~\eqref{eq:irregular}.

For a window present at $u_1$, a first success at visit $j$ also requires survival to the last target sample $w_j$. Since lifetime and emission are independent, the probability of this outcome is $h_{ij}G(w_j-u_1)$. Summing over visits gives Equation~\eqref{eq:firsthit}, with unit survival weights for windows that outlive the schedule. We apply the recovery probability $\eta$ once to the resulting sum.

\subsection{Measured scan starts and uninterrupted emission}\label{app:scan-starts}

For point sampling in Figure~\ref{fig:priceanchor}, we measure the two within-visit intervals between consecutive A-scan starts. All three measured starts are available for 996 cadences. For the remaining 17 we use the published cadence start with offsets of 0, 10 and 20 minutes. We use these times for both the within-visit intervals and the gaps to subsequent visits.

If continuous emission is required during each A scan, the window must remain ON from the start of the scan to its end. For three scans of duration $d$, this adds a factor $e^{-3r_{\rm off}d}$ to the ON-to-ON element of $B_j$. In this case, the two $p_{11}$ factors are evaluated over the free intervals between the end of one scan and the start of the next scan. For example, in the case of five-minute scans which start ten minutes apart, each free interval is five minutes, and the last scan ends 25 minutes after the first start. Since the window has to survive until that end time, we use it as the endpoint of the full transition when we compute the failed paths, as the start of the gap to the next visit, and in the survival weight. Note that we recover point sampling by taking $d=0$.

In the archive metadata, we found matches for 1007 of the 1013 selected cadence starts, and we recovered three ON scans for 996 cadences and all six scans for 979 cadences. Among the 996 cadences with three measured ON scans, the median separation between consecutive A-scan starts is 11.35 minutes. In the case of $q=0.3$ and $\tau_{\rm c}=10$ minutes, the upper limit for the full 882-target schedule is 28.7\% for point sampling, while it is 49.9\% when the emission has to persist throughout each five-minute A scan. On the other hand, the nominal starts for all 1013 cadences give 25.4 and 42.6\%, respectively. For the 882-target schedule with measured and nominal starts, the point-sampled limit has its minimum of 8.30\% at $\tau_{\rm c}=1.61$ days. If we require emission throughout each scan, the minimum shifts to 8.31\% at 1.77 days.

\section{Count likelihood, parameter inference and numerical validation}\label{app:likelihood-priors}

\subsection{Alternative parameter priors}\label{app:priors}

The baseline prior is log-uniform over $0.04\leq\lambda_\star\leq0.40$,
$1\,{\rm hr}\leq\mu\leq1825\,{\rm d}$ and
$5\,{\rm min}\leq\tau_{\rm c}\leq365\,{\rm d}$, and uniform over
$0.10\leq q\leq0.60$. In contrast, the wide prior widens the abundance range to $0.004\leq\lambda_\star\leq4.0$ and sets $q\in[0.01,0.99]$, while the lifetime and correlation-time priors are the same. Both priors assign probability
$1/4$ to each lifetime family and are compared on the same simulated histories.
Note that the model allows multiple extant windows per target, and thus the case of $\lambda_\star>1$ is also included.

In the case of the long-lived Weibull $k=2$ scenario at $s=100$ with both emission parameters inferred, the success fraction of the six-panel pair counts decreases from $0.750$ under the baseline prior to $0.000$ under the wide prior (Wilson 95\% interval $[0.000,0.004]$). The mean generating-model probability also decreases from $0.920$ to $0.237$. This is because an exponential law with $\lambda_\star=0.180$, $\mu=197$~d, $q=0.668$ and $\tau_{\rm c}=17.9$~d closely matches the generating counts, and its Kullback--Leibler separation is only $5.6\times10^{-4}$ nats at $s=1$. We describe the minimization procedure in Appendix~\ref{app:model-separation}. Note that this alternative is excluded by the baseline prior because of $q\leq0.60$. Since the mean lifetime of this alternative differs by a factor of 1.85, we average the lifetime intervals over models.

If we change the lifetime prior density from $\mu^{-1}$ to $\mu^{-0.5}$, the maximum-posterior law changes in 47.4\% of paired realizations,
averaged over the four baseline scenarios. On the other hand, for the controlled Weibull $k=2$ population, widening the abundance and ON-fraction bounds changes the success fraction only from 0.857 (baseline) to 0.868 (wide), with a Wilson 95\% interval of $[0.846,0.888]$ for the wide prior. A $\mu^{-1.5}$ prior gives 0.788 with a Wilson interval of $[0.762,0.812]$
(Appendix~\ref{app:controlled}).

\subsection{Parameter compensation under the baseline prior}\label{app:compensation}

\begin{figure*}[!t]
\centering
\includegraphics[width=0.96\textwidth]{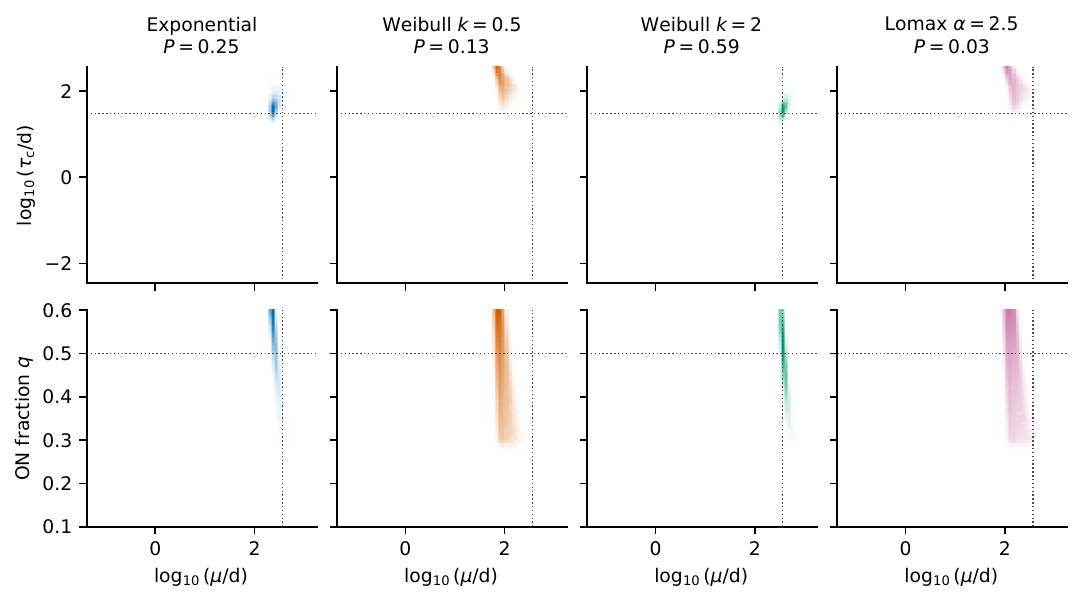}
\caption{Parameter posteriors for the four lifetime laws fitted to one realization of the long-lived Weibull $k=2$ population at $s=10$ under the baseline prior. The realization with the median posterior probability for the generating law is shown. The correlation time (upper panels) and the ON fraction (lower panels) are plotted as functions of the mean lifetime. The dotted lines represent the generating values. Each panel title gives the posterior probability of the fitted law.\\
{Alt text: The upper and lower panels show how correlation time and the fraction of time spent emitting vary with mean lifetime for each of four laws. Dotted lines mark the generating values.}}
\label{fig:compensation}
\end{figure*}

In Figure~\ref{fig:compensation}, we show the posterior distributions of the four lifetime laws for one realization of the long-lived Weibull $k=2$ scenario at $s=10$ under the baseline prior, for which the generating-model probability is equal to the median. We can see that the same counts are explained by the competing laws with different mean lifetimes, because the emission parameters are adjusted. In particular, in the case of the Weibull $k=0.5$ and Lomax laws, the posteriors approach the upper bound of the baseline prior on $q$. This is the reason why the four laws stay near their prior probability in Section~\ref{sec:synthetic_results} when we use only the pair counts.

\subsection{Averaging over the unknown abundance}\label{app:abundance}

For a given set of lifetime and emission parameters, the mean of each count scales linearly with abundance. We use this dependence to average over $\lambda_\star$ analytically, both for independent panels and for full detection histories. Let $K$ be the total observed count and $B$ the total expected count for unit abundance. With a log-uniform
prior between $l$ and $u$, the abundance-dependent factor in the
Poisson likelihood averages to
\begin{equation*}
 \frac{1}{\ln(u/l)}
 \int_l^u \lambda_\star^{K-1}e^{-B\lambda_\star}\,d\lambda_\star .
\end{equation*}
For $B>0$, this integral can be evaluated with the incomplete gamma
function for positive counts or the exponential integral when no
windows were detected.

To obtain the evidence for a lifetime law, we multiply this average
by the category factors $b_j^{K_j}/K_j!$ for all categories $j$,
where $b_j$ is the expected count at unit abundance. Then, we average over the priors of the remaining free parameters. Since the four lifetime laws have equal prior probabilities, normalizing their evidences to sum to one gives the model probabilities in
Section~\ref{sec:synthetic_setup}.

Multiplying every panel size by $c$ multiplies each $b_j$ and $B$ by $c$. With $\lambda' = c\lambda_\star$, the factor $c^K$ from the category counts cancels the factor $c^{-K}$ from the integral. Dividing both prior bounds by $c$ then preserves the integration range in $\lambda'$ and the normalization $\ln(u/l)$, so each model evidence is unchanged. We checked this identity at $c=4.55$ for the long-lived Weibull $k=2$ population at $s=10$. Across both priors and 1,024 realizations per design, the largest absolute change in any model probability was below $7.6\times10^{-13}$.

Keeping the abundance bounds fixed gives the range $[cl,cu]$ in $\lambda'$. We evaluated the evidence separately for this case using the unrounded value of $c$ from Section~\ref{sec:observingbaseline}. For example, in the 30,000 matched two-epoch realizations at $s=10$ under the baseline prior, the posterior probability of the generating law changed by as much as 0.0195. No realization crossed the 0.9 threshold.

\subsection{Expected counts and numerical validation}\label{app:numerical-validation}

In Table~\ref{tab:paircounts}, we list the expected counts for the four populations in Table~\ref{tab:truth}. Targets are disjoint between panels, and each lag panel counts windows detected at both epochs. Note that the Price-schedule panel follows only the initial cohort.

\begin{table*}

\caption{Expected counts per independent 882-target panel}
\label{tab:paircounts}
\centering
\resizebox{\linewidth}{!}{\begin{tabular}{lccccccc}
\toprule
Scenario & $\Lambda_0$ & $\Lambda_{1\,{\rm hr}}$ & $\Lambda_{1\,{\rm d}}$ & $\Lambda_{30\,{\rm d}}$ & $\Lambda_{180\,{\rm d}}$ & $\Lambda_{365\,{\rm d}}$ & $\Lambda_{\rm P}$ \\
\midrule
Short exponential & 14.1 & 6.69 & 1.04 & $2.6\times10^{-13}$ & $1.9\times10^{-78}$ & $8.6\times10^{-159}$ & 10.8\\
{Mid stretched tail} & 42.3 & 41.1 & 22.9 & 7.45 & 1.77 & 0.543 & 44.1\\
{Long sharp cutoff} & 105.8 & 105.8 & 103.8 & 66.4 & 28.5 & 11.1 & 107.4\\
{Long power-law tail} & 42.3 & 42.3 & 42.0 & 32.8 & 12.2 & 5.62 & 42.6\\
\bottomrule
\end{tabular}}
\par\smallskip\begin{minipage}{\textwidth}\small Poisson means from Equations~\eqref{eq:synsnap}--\eqref{eq:synprice} with unit recovery. Lag columns count same-window pairs. The Price column counts initially present windows satisfying at least one three-ON cadence and excludes new births. Values are rounded to the displayed precision.\end{minipage}
\end{table*}

In order to see how the mean baseline probability in Section~\ref{sec:synthetic_results} arises, let us consider the intermediate-lifetime Weibull $k=0.5$ population. By averaging over its seven-panel realizations under the baseline prior, we obtain probabilities of 0.177, 0.299, 0.127 and 0.397 for the exponential, Weibull $k=0.5$, Weibull $k=2$ and Lomax laws, respectively. Thus, the largest average probability belongs to another decreasing-hazard law. For the long-lived Weibull $k=2$ population, the corresponding probabilities are 0.242, 0.267, 0.229 and 0.262. In this case, the count data distribute the support across all four families.

In the initial sample-size comparisons and hazard-direction fits we used 512 independent realizations per condition, increasing the number to 1,024 near a transition or when the binomial interval was too wide. The maximum Wilson 95\% half-width for the success fraction in the pair-count scaling runs was 0.0302. Under the baseline prior, a wrong family attained posterior probability 0.9 in at most 4.7\% of realizations in any scaling condition and 2.5\% in any controlled pair-count condition. In both comparisons, the greatest wrong-law fraction occurred for the stretched Weibull population when both emission parameters were free.

After marginalizing the abundance analytically (Appendix~\ref{app:abundance}), we used scrambled Sobol importance cubature for the remaining parameters. For the three-epoch comparison we checked the first eight realizations and selected extreme cases in each condition. All 167 conditions passed the refinement test on this subset, with changes below 0.01 in model probabilities and 0.02 dex in the reported $\mu$ quantiles. A further check near the 0.9 threshold changed six classifications in the initial matched two-epoch sample for the long-lived Weibull $k=2$ population at $s=10$ under the baseline prior, reducing the number of successes from 186 to 182 out of 1,024.

For this population we therefore generated 30,000 new realizations for each matched design at each of $s=10$ and 11. We used independent samples across designs and sizes and reused the counts within each sample for both priors and both abundance scales. The simulated histories include windows born between visits. We integrated over $q$, $\log\mu$ and $\log\tau_{\rm c}$ by composite Gauss--Legendre quadrature. We repeated the integration at higher order for every hundredth realization and for all cases within 0.004 of the 0.9 threshold under any of these fits. No success classification changed in this check. The results for these designs at $s=10$ and 11 in Sections~\ref{sec:three-epoch} and~\ref{sec:observingbaseline} and Table~\ref{tab:gbt-validation} use the new samples alone.

Direct simulations of births, lifetimes and emission paths for $4\times10^5$ targets in each of four cases reproduced the means, variances and covariances within 2.9 standard errors.

As an independent check of the Sobol importance calculation, we used $1.7\times10^7$ Sobol nodes drawn from the prior, without an importance proposal. Across eight three-epoch cases, the log evidences agreed with the adaptive
calculation to within $6\times10^{-4}$.

\section{Survey-design controls and robustness}\label{app:controls-robustness}

\subsection{External information on intermittency}\label{app:external}

In Section~\ref{sec:ident_conditions}, we combine one snapshot count with the associated-pair counts at five lags of 1 hr and 1, 30, 180 and 365 days. With $882s$ targets per panel, this design uses $5292s$ distinct targets and $9702s$ target-epoch measurements. Here, we compare three treatments of the intermittency, namely the inference of both $q$ and $\tau_{\rm c}$, exact external knowledge of $q$ alone, and exact knowledge of both $q$ and $\tau_{\rm c}$. The three treatments share the same simulated data and the baseline prior for the free parameters.

At $s=30$, the long-lived Weibull $k=2$ law is identified in 34.3\% of realizations when both $q$ and $\tau_{\rm c}$ are inferred, in 78.8\% when $q$ is known, and in 85.4\% when both are known (Wilson 95\% interval, 83.1--87.4\%). All three treatments use 158,760 distinct targets and 291,060 target-epoch measurements, and the expected counts include 9468.1 pairs in total across the five lags, of which 333.5 are at 365 days. With known $q$, the criterion is first met at $s=100$, where all realizations identify the law, while $s=30$ is sufficient when both parameters are known. The cases with both parameters inferred or fixed are shown in Figure~\ref{fig:three-epoch}. No other generating law meets the criterion by $s=100$ in this experiment, even when both emission parameters are known.

\subsection{The controlled population}\label{app:controlled}

In the four scenarios of Table~\ref{tab:truth}, each lifetime law has its own abundance, mean lifetime and emission parameters. In order to remove these differences, we also set $\lambda_\star=0.16$, $\mu=30$ days and $q=0.3$ for all four laws. In addition to a snapshot panel, we use five lags spaced logarithmically between $0.001\Delta_{\max}$ and $\Delta_{\max}$. We consider $\tau_{\rm c}/\mu$ in $\{0.01,0.1,1,10\}$ and $\Delta_{\max}/\mu$ in $\{0.03,0.1,0.3,1,3,10\}$. We first simulate 128 realizations of each condition for 882 and 8820 targets per panel, then use these results to select designs for independent tests at additional sample sizes.

Under the baseline prior we identify the controlled Weibull $k=2$ population in 85.7\% of realizations (Wilson 95\% interval, 83.5--87.8\%) with 5292 targets per panel, $\tau_{\rm c}=300$ days and $\Delta_{\max}=90$ days. Among the selected controlled designs tested under this prior, this is the smallest panel size at which we met the criterion. The six panels require 31,752 distinct targets and 58,212 target-epoch measurements. In order of increasing lag, the expected pair counts are 253, 249, 228, 123 and 0.0353. Although the total is about 850, almost none occur at the longest lag. The lifetime shape is constrained by how the pairs are distributed among the lags. Note that the correlation time of this design is longer than all the lags, and the conditional ON probability $p_{11}$ decreases only to 0.82 at the longest lag. Thus, the emission changes little within the lags, which is a favorable case for the pair counts.

None of the other three laws meets the criterion in any of the tested conditions. With the same design and 5292 targets per panel, no realization reaches a posterior probability of 0.9 for the exponential, Weibull $k=0.5$ and Lomax laws. The largest success fractions over the tested conditions are 4.5\% for the exponential law and 59.7\% for Weibull $k=0.5$, both with 88,200 targets per panel, and 14.8\% for the Lomax law in the exploratory grid with 8820 targets per panel.

\subsection{Controls for the three-epoch comparison}\label{app:three-epoch}

In Figure~\ref{fig:three-epoch-designs}, we compare three designs which retain detections and missed visits. The first uses the snapshot and five lag panels of the pair-count design, retaining all three exclusive histories in each lag panel. The second matches the separations of the four triples by assigning each of the 12 epoch pairs its own panel of $404s$ targets, including pairs at repeated separations. For the triples, we use the fixed spacing $(0,\Delta_j,\Delta_{j+1})$ from each five-lag set and record all seven exclusive histories of Equation~\eqref{eq:history-exclusive}. In this order, the three designs use $5292s$, $4848s$ and $3232s$ distinct targets, or $9702s$, $9696s$ and $9696s$ target-epoch measurements.

Table~\ref{tab:gbt-validation} compares the two matched designs at the GBT abundance limit with the prior bounds held fixed. At each budget and for each prior, the same realizations succeed as at the benchmark abundance. The intervals quantify Monte Carlo uncertainty at each survey size. Rounding the $s=10$ allocation to 36,792 targets per three-epoch panel and 18,396 per two-epoch panel gives 441,504 measurements in either design and changes the success fractions by at most 0.01 percentage point.

\begin{table*}[!t]
\caption{Identification of the long-lived Weibull $k=2$ law at the GBT abundance limit with complete recovery. Each design uses 30,000 realizations per size. The two designs use the same budget of approximately $4.41\times10^5$ ($s=10$) or $4.86\times10^5$ ($s=11$) target-epochs. Rates and pointwise 95\% Wilson intervals are in percent.}
\label{tab:gbt-validation}
\centering
\vspace{0.6em}
\begin{tabular}{clrrrcrrr}
\toprule
 & & \multicolumn{3}{c}{Three-epoch histories} & & \multicolumn{3}{c}{Matched two-epoch histories}\\
\cmidrule(lr){3-5}\cmidrule(lr){7-9}
$s$ & Prior & Successes & Rate & 95\% interval & & Successes & Rate & 95\% interval\\
\midrule
10 & Baseline & 24,660 & 82.20 & 81.76--82.63 &  & 5,260 & 17.53 & 17.11--17.97\\
10 & Wide & 23,843 & 79.48 & 79.02--79.93 &  & 621 & 2.07 & 1.91--2.24\\
\addlinespace[2pt]
11 & Baseline & 25,434 & 84.78 & 84.37--85.18 &  & 5,657 & 18.86 & 18.42--19.30\\
11 & Wide & 24,752 & 82.51 & 82.07--82.93 &  & 736 & 2.45 & 2.28--2.63\\
\bottomrule
\end{tabular}
\end{table*}

For the long-lived Weibull $k=2$ law at $s=100$, the first and second two-epoch controls reach 88.7 and 83.6\% success under the baseline prior and 53.2 and 59.4\% under the wide prior. On the other hand, the triples reach 100\% under both priors. For the long-lived Lomax law at $s=100$, the separation-matched two-epoch control records no successes under the baseline prior. In the triples, both priors give 86.1\% success for Lomax and 69.4\% for the stretched Weibull. The short exponential population has few recurrences beyond one day, and its mean posterior probability for the generating law is 0.368 in the triples at $s=100$ under the baseline prior. Across the three-epoch conditions fitted with the generating emission and recovery models, at most 3.9\% of realizations confidently select an incorrect family.

\begin{figure*}[!t]
\centering
\includegraphics[width=0.96\textwidth]{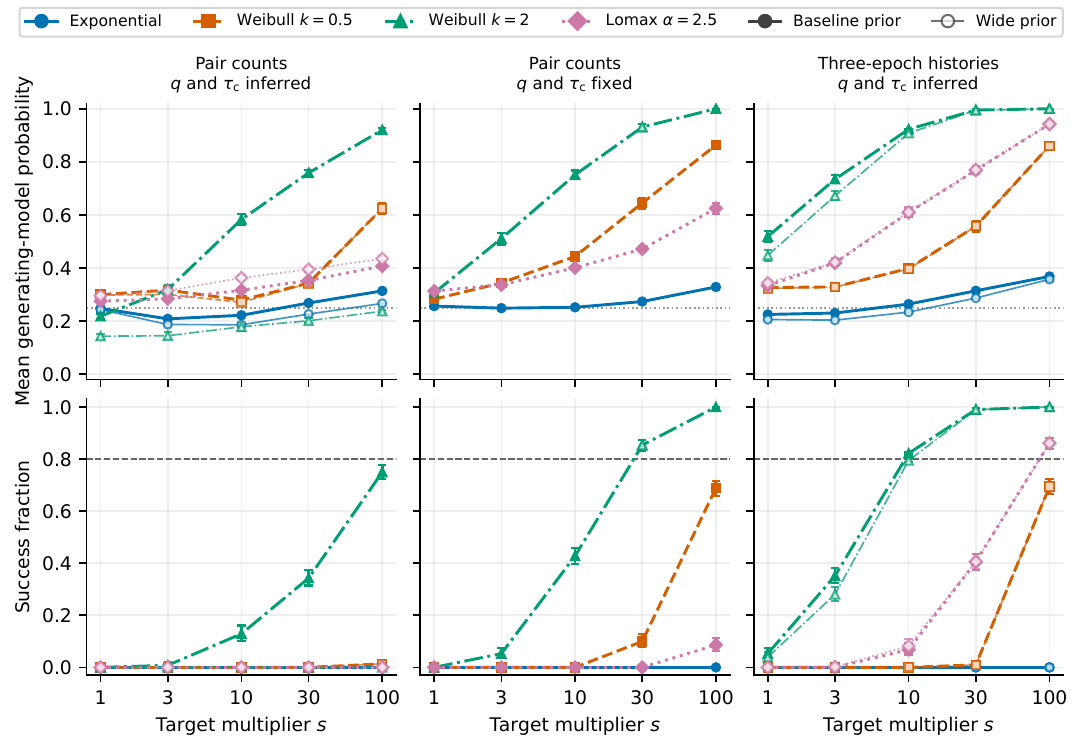}
\caption{Identification of the lifetime law from pair counts at five lags with $q$ and $\tau_{\rm c}$ fitted (left) or fixed (center). The right panels use three-epoch histories with both emission parameters fitted. The long-lived Weibull $k=2$ points at $s=10$ in the right column use 30,000 realizations. Rows and symbols are as in Figure~\ref{fig:three-epoch-designs}.\\
{Alt text: Six panels compare models with inferred and fixed emission parameters. Three visits identify the long-lived Weibull law at smaller sample sizes than either pair-count design.}}
\label{fig:three-epoch}
\end{figure*}

The two pair-count controls in Figure~\ref{fig:three-epoch} retain only the number of associated repeats in each of the five lag panels, along with the snapshot count. Table~\ref{tab:pair-vs-triples} lists their success fractions under the baseline prior beside those of the triples. Under the wide prior, the pair counts with both parameters inferred give zero success for the long-lived Weibull $k=2$ population at $s=100$. Furthermore, in the long-lived Lomax population at this size, the median widths of the 90\% intervals for $\log_{10}\mu$ and $\log_{10}\tau_{\rm c}$ are 0.94 and 0.52 dex with pair counts and 0.09 and 0.07 dex with triples.

For the controlled Weibull $k=2$ population with $\mu=30$ days and $\tau_{\rm c}=300$ days, the first tested multipliers meeting the identification criterion are $s=6$ for pair counts and for exclusive two-epoch histories on the same panels, $s=3$ for the separation-matched two-epoch control, and $s=2$ for triples under both priors. The triples identify the law in 89.4\% of realizations at 1616 targets per panel, while the pair-count design requires 5292 targets per panel.

For the hazard-direction fits (Figure~\ref{fig:hazard}), $k$ has a log-uniform prior on $[0.3,3]$. The results are described in Section~\ref{sec:hazard-direction}. Our numerical checks are described in Appendix~\ref{app:numerical-validation}, and we examine in Section~\ref{sec:scope} how the identification of the lifetime law is affected by the assumptions about emission and recovery.

\subsection{How closely other lifetime laws fit the counts}\label{app:model-separation}

In this subsection, we fit the parameters of each alternative lifetime law to the expected counts of the generating population for each design. If an alternative reproduces all these counts, we cannot distinguish it from the generating population under this design. In order to quantify how well the two are separated, we calculate the expected log likelihood ratio in favor of the generating law. When the categories are independent Poisson variables with means $a_h$ under the generating model and $b_h$ under the alternative at $s=1$, this quantity is the Kullback--Leibler divergence in nats,
\begin{equation}
 D(a\Vert b)=\sum_h\left[a_h\ln\frac{a_h}{b_h}+b_h-a_h\right].
 \label{eq:design-poisson-kl}
\end{equation}
Note that a category whose mean is zero under the generating model contributes $b_h$ to the sum. On the other hand, the divergence becomes infinite if the alternative assigns zero probability to a count which is allowed by the generating model. Scaling the exposure by $s$ scales the divergence by the same factor. For a single snapshot, all four laws can reproduce the same mean by matching the product $\lambda_\star q$, giving a minimum divergence of zero.

For each repeat-visit design, we fit the parameters of every alternative and report the smallest divergence. If we fix both emission parameters, the free parameters are the abundance and the mean lifetime. We used 16 starting points, checked the
minimum with a second optimizer and expanded the parameter range
when the optimum lay at a boundary.

At $s=1$, the minimum divergence for the long-lived Weibull $k=2$ scenario is 0.027 nats for pair counts within the bounds of the baseline prior. It increases to 0.039 for exclusive two-epoch histories at the separations of the triples and 0.52 for the triples themselves. For the long-lived Lomax population, the corresponding values are $8\times10^{-8}$, $8.9\times10^{-5}$ and 0.055. The controlled Weibull $k=2$ population gives 0.48, 1.18 and 2.07 nats. These separations compare expected counts at the best-fitting alternative parameters, while posterior model probabilities also account for the prior volume over which a family fits the data, as illustrated by the prior comparison in Appendix~\ref{app:priors}.

\subsection{Timing at fixed observing cost}\label{app:fixed-budget-timing}

The three schedules of Section~\ref{sec:fixed-budget} are constructed as follows. For Archive, we use the recorded A-scan starts at each visit. For Wide, we sample sets of within-visit scan times from the archive. To construct Revisit, we draw uniformly from the 93 target labels visited more than once in these 979 visits. We then draw uniformly from the consecutive visit pairs for the selected label, keeping the actual gap together with the A-scan times from both visits. We fix all three schedules before generating any detections. Two archival cadences share five scans, and we count both in the nominal budget. In the likelihood, the categories for a two-visit target distinguish detections at the first visit only, the second visit only, and both. The last category supplies the repeat detections and contributes once to the likelihood.

We used the Revisit allocation of Section~\ref{sec:fixed-budget} to vary the interval between visits while keeping every within-visit scan spacing fixed. The 489 paired targets received either the intervals drawn from the archive, one common interval of 2.4 hr, 7 days or 180 days, or an equal mixture with 163 targets per fixed interval, and the remaining target received one visit. Each simulation uses the same 979 nominal visits.

In the long-lived Lomax population, the expected number of associated pairs decreases from 23.45 to 6.77 when the fixed interval is increased from 2.4 hr to 180 days, while the largest fractional difference between the pair counts predicted by any two of the four lifetime laws increases from about $2\times10^{-5}$ to 0.946 at the same continuous population parameters. Thus, the longer gap produces fewer pairs, but it separates the predictions more strongly. However, the mean posterior probability of the generating law increases only from 0.249 to 0.268 under the baseline prior and to 0.281 under the wide prior. If we give the four populations equal weight, the seven-day design has the highest average generating-family probability among the tested designs, 0.2565 under the baseline prior and 0.2589 under the wide prior, which is still close to the prior probability of 0.25. Therefore, at this observing budget, none of the tested revisit intervals identifies the lifetime law.

\subsection{Robustness to emission and recovery assumptions}\label{app:robustness}

In order to test the robustness of our results, we simulate births, lifetimes, emission paths and signal recovery of individual windows for the two long-lived scenarios. Then, we fit the model of Section~\ref{sec:three-epoch} to these simulated data. We vary the emission by drawing Weibull ON and
OFF durations (shape $0.5$ at the Markov means), drawing $q$ and
$\log_{10}\tau_{\rm c}$ independently for each window (beta and normal
distributions of standard deviations 0.15 and 0.5, centered at their
generating values), or imposing a periodic square wave with a random phase
and ON fraction $q$. In the per-window recovery case, a recovery probability drawn from a Beta(2,2) distribution is applied at all epochs for a given window. We also test common efficiencies of 0.5 and
0.127 under fixed and fitted recovery. In Table~\ref{tab:robustness}, we report both the correct identification and the confident selection of a different law.

\begin{table*}[!t]

\caption{Three-epoch identification when the simulated emission or recovery departs from the fitted model, for four chained three-epoch panels under the baseline prior.}
\label{tab:robustness}
\centering
\resizebox{\linewidth}{!}{\begin{tabular}{llcccccccc}
\toprule
 & & \multicolumn{4}{c}{Long-lived Weibull $k=2$} & \multicolumn{4}{c}{Long-lived Lomax}\\
\cmidrule(lr){3-6}\cmidrule(lr){7-10}
 & Recovery & \multicolumn{2}{c}{Success} & \multicolumn{2}{c}{Wrong law} & \multicolumn{2}{c}{Success} & \multicolumn{2}{c}{Wrong law}\\
Simulated departure & in the fit & $s=10$ & $s=100$ & $s=10$ & $s=100$ & $s=10$ & $s=100$ & $s=10$ & $s=100$\\
\midrule
None & 1 & 0.82 & 1.00 & 0.01 & 0.00 & 0.07 & 0.86 & 0.01 & 0.01\\
Weibull ON/OFF durations & 1 & 0.96 & 1.00 & 0.00 & 0.00 & 0.03 & 0.25 & 0.23 & 0.47\\
Spread in $q$ and $\tau_{\rm c}$ & 1 & 0.88 & 1.00 & 0.01 & 0.00 & 0.00 & 0.01 & 0.36 & 0.94\\
Square wave, period 1\,d & 1 & 0.00 & 0.00 & 1.00 & 1.00 & 0.00 & 0.00 & 0.59 & 0.93\\
Square wave, period 30\,d & 1 & 0.89 & 1.00 & 0.06 & 0.00 & 0.00 & 0.00 & 0.93 & 0.97\\
Per-window recovery & 1 & 0.00 & 0.00 & 0.99 & 1.00 & 0.00 & 0.09 & 0.02 & 0.23\\
Recovery 0.5 & 1 & 0.00 & 0.00 & 0.72 & 1.00 & 0.00 & 0.49 & 0.02 & 0.04\\
Recovery 0.5 & 0.5 & 0.11 & 0.84 & 0.00 & 0.01 & 0.00 & 0.03 & 0.00 & 0.00\\
Recovery 0.5 & fitted & 0.11 & 0.84 & 0.00 & 0.00 & 0.00 & 0.01 & 0.00 & 0.00\\
Recovery 0.127 & 1 & 0.00 & 0.00 & 0.00 & 0.00 & 0.00 & 0.00 & 0.00 & 0.00\\
Recovery 0.127 & 0.127 & 0.00 & 0.02 & 0.00 & 0.00 & 0.00 & 0.00 & 0.00 & 0.00\\
Recovery 0.127 & fitted & 0.00 & 0.00 & 0.00 & 0.00 & 0.00 & 0.00 & 0.00 & 0.00\\
\bottomrule
\end{tabular}}
\par\smallskip
\begin{minipage}{0.9\textwidth}\small Success and wrong law give the fractions of realizations in which the generating law or another law, respectively, reaches a posterior probability of 0.9. The first row assumes the correct model and uses 30,000 realizations for Weibull $k=2$ at $s=10$ (Table~\ref{tab:gbt-validation}). All other entries use 512 or 1,024 realizations per condition. A fitted common recovery probability has a uniform prior on $[0.05,1]$. For Lomax with recovery 0.5 fitted as 1, the 90\% intervals of $\mu$ contain the generating value in none of the realizations at $s=100$.\end{minipage}
\end{table*}

At $s=10$, the long-lived Weibull $k=2$ identification fraction is 0.96 with Weibull ON/OFF durations, 0.88 with source-to-source variation in switching and 0.89 for the 30-day square wave. However, the one-day period aligns with the observing lags and leads the fit to select the opposite Weibull shape. For Lomax at $s=100$, the largest success fraction across these emission departures is 0.25. With a common recovery efficiency of 0.5 included in the fit, the $k=2$ success fraction rises from 0.11 at $s=10$ to 0.84 at $s=100$. With complete recovery, the same population meets the criterion under the baseline prior at $s=10$. In contrast, at a common efficiency of 0.127, it remains below the criterion at both tested sizes, even when the efficiency is known. For window-dependent recovery, fitting unit efficiency gives a confidently incorrect law in 99\% of realizations at $s=10$ for this population. We discuss the implications for cadence selection and recovery calibration in Section~\ref{sec:scope}.

\bibliographystyle{setipasj}
\bibliography{references}

\begin{thebibliography}{}
\bibitem[Asgharian et~al.(2002)]{Asgharian2002}
Asgharian, M., M'Lan, C.~E., \& Wolfson, D.~B. 2002, J. Am. Stat. Assoc., 97, 201

\bibitem[{Astropy Collaboration}(2013)]{Astropy2013}
{Astropy Collaboration} 2013, \aap, 558, A33

\bibitem[{Astropy Collaboration}(2018)]{Astropy2018}
{Astropy Collaboration} 2018, \aj, 156, 123

\bibitem[{Astropy Collaboration}(2022)]{Astropy2022}
{Astropy Collaboration} 2022, \apj, 935, 167

\bibitem[Balbi \& {\v C}irkovi{\'c}(2021)]{BalbiCirkovic2021}
Balbi, A., \& {\v C}irkovi{\'c}, M.~M. 2021, \aj, 161, 222

\bibitem[Balbi \& Grimaldi(2024)]{BalbiGrimaldi2024}
Balbi, A., \& Grimaldi, C. 2024, \aj, 167, 119

\bibitem[Bena(2006)]{Bena2006}
Bena, I. 2006, Int. J. Mod. Phys. B, 20, 2825

\bibitem[{Breakthrough Listen}(2019)]{BLData2019}
{[dataset]} {Breakthrough Listen} 2019, 1327 Star Analysis and Public Data Release 1, Berkeley SETI Research Center, \url{https://seti.berkeley.edu/listen2019/}

\bibitem[Brzycki et~al.(2022)]{Brzycki2022}
Brzycki, B., et~al. 2022, \aj, 163, 222

\bibitem[Brzycki et~al.(2023)]{Brzycki2023}
Brzycki, B., Siemion, A. P.~V., de~Pater, I., Cordes, J.~M., Gajjar, V., Lacki, B., \& Sheikh, S. 2023, \apj, 952, 46

\bibitem[Cordes et~al.(1997)]{CordesLazioSagan1997}
Cordes, J.~M., Lazio, T. J.~W., \& Sagan, C. 1997, \apj, 487, 782

\bibitem[Cormack(1964)]{Cormack1964}
Cormack, R.~M. 1964, Biometrika, 51, 429

\bibitem[Croft(2026)]{Croft2026}
Croft, S. 2026, arXiv:2611.31943

\bibitem[Czech et~al.(2026)]{Czech2026}
Czech, D.~J., et~al. 2026, arXiv:2607.23651

\bibitem[Daley \& Vere-Jones(2003)]{DaleyVereJones2003}
Daley, D.~J., \& Vere-Jones, D. 2003, An Introduction to the Theory of Point Processes, Volume I: Elementary Theory and Methods, 2nd ed. (New York: Springer)

\bibitem[Davenport(2019)]{Davenport2019}
Davenport, J. R.~A. 2019, arXiv:1907.04443

\bibitem[Drake(1965)]{Drake1965}
Drake, F.~D. 1965, in Current Aspects of Exobiology, ed. G.~Mamikunian \& M.~H. Briggs (Oxford: Pergamon Press), 323

\bibitem[Eick et~al.(1993)]{EickMasseyWhitt1993}
Eick, S.~G., Massey, W.~A., \& Whitt, W. 1993, Oper. Res., 41, 731

\bibitem[Enriquez et~al.(2017)]{Enriquez2017}
Enriquez, J.~E., et~al. 2017, \apj, 849, 104

\bibitem[Fan et~al.(2025)]{Fan2025}
Fan, P., Wright, J.~T., \& Lazio, T. J.~W. 2025, \apjl, 990, L1

\bibitem[Garrett(2026)]{Garrett2026}
Garrett, M.~A. 2026, Acta Astronaut., 238, 160

\bibitem[Garrett \& Siemion(2023)]{GarrettSiemion2023}
Garrett, M.~A., \& Siemion, A. P.~V. 2023, \mnras, 519, 4581

\bibitem[Glade et~al.(2012)]{Glade2012}
Glade, N., Ballet, P., \& Bastien, O. 2012, Int. J. Astrobiol., 11, 103

\bibitem[Gobat \& Hong(2016)]{GobatHong2016}
Gobat, R., \& Hong, S.~E. 2016, \aap, 592, A96

\bibitem[Goldenshluger(2016)]{Goldenshluger2016}
Goldenshluger, A. 2016, Adv. Appl. Probab., 48, 1117

\bibitem[Gray(2020)]{Gray2020}
Gray, R.~H. 2020, Int. J. Astrobiol., 19, 299

\bibitem[Grimaldi(2023)]{Grimaldi2023}
Grimaldi, C. 2023, \aj, 165, 199

\bibitem[Grimaldi(2026)]{Grimaldi2026}
Grimaldi, C. 2026, \aj, 171, 154

\bibitem[Harris et~al.(2020)]{Harris2020}
Harris, C.~R., et~al. 2020, Nature, 585, 357

\bibitem[Houston et~al.(2021)]{Houston2021}
Houston, K.~M., Siemion, A. P.~V., \& Croft, S. 2021, \aj, 162, 151

\bibitem[Hunter(2007)]{Hunter2007}
Hunter, J.~D. 2007, Comput. Sci. Eng., 9, 90

\bibitem[Jolly(1965)]{Jolly1965}
Jolly, G.~M. 1965, Biometrika, 52, 225

\bibitem[Kendall et~al.(1997)]{Kendall1997}
Kendall, W.~L., Nichols, J.~D., \& Hines, J.~E. 1997, Ecology, 78, 563

\bibitem[Kipping(2021)]{Kipping2021}
Kipping, D. 2021, Res. Notes AAS, 5, 44

\bibitem[Kipping \& Gray(2022)]{KippingGray2022}
Kipping, D., \& Gray, R. 2022, \mnras, 515, 1122

\bibitem[Kipping et~al.(2020)]{KippingFrankScharf2020}
Kipping, D., Frank, A., \& Scharf, C. 2020, Int. J. Astrobiol., 19, 430

\bibitem[Lacki(2024)]{Lacki2024}
Lacki, B.~C. 2024, \apj, 966, 182

\bibitem[Lebofsky et~al.(2019)]{Lebofsky2019}
Lebofsky, M., et~al. 2019, PASP, 131, 124505

\bibitem[Lineweaver(2001)]{Lineweaver2001}
Lineweaver, C.~H. 2001, \icarus, 151, 307

\bibitem[Lomax(1954)]{Lomax1954}
Lomax, K.~S. 1954, J. Am. Stat. Assoc., 49, 847

\bibitem[Maccone(2010)]{Maccone2010}
Maccone, C. 2010, Acta Astronaut., 67, 1366

\bibitem[Marcy(2026)]{Marcy2026}
Marcy, G.~W. 2026, arXiv:2612.12114 [physics.pop-ph]

\bibitem[Margot et~al.(2021)]{Margot2021}
Margot, J.-L., et~al. 2021, \aj, 161, 55

\bibitem[Margot et~al.(2023)]{Margot2023}
Margot, J.-L., et~al. 2023, \aj, 166, 206

\bibitem[Mason et~al.(2026)]{Mason2026}
Mason, L.~A., Garrett, M.~A., \& Siemion, A. P.~V. 2026, \mnras, 545, staf2112

\bibitem[McKinney(2010)]{McKinney2010}
McKinney, W. 2010, in Proceedings of the 9th Python in Science Conference, 56

\bibitem[Pollock(1982)]{Pollock1982}
Pollock, K.~H. 1982, J. Wildl. Manage., 46, 752

\bibitem[Price et~al.(2020)]{Price2020}
Price, D.~C., et~al. 2020, \aj, 159, 86

\bibitem[Sandberg et~al.(2018)]{SandbergDrexlerOrd2018}
Sandberg, A., Drexler, E., \& Ord, T. 2018, arXiv:1806.02404

\bibitem[Seber(1965)]{Seber1965}
Seber, G. A.~F. 1965, Biometrika, 52, 249

\bibitem[Sheikh(2020)]{Sheikh2020}
Sheikh, S.~Z. 2020, Int. J. Astrobiol., 19, 237

\bibitem[Sheikh et~al.(2025)]{Sheikh2025}
Sheikh, S.~Z., Huston, M.~J., Fan, P., Wright, J.~T., Beatty, T., Martini, C., Kopparapu, R., \& Frank, A. 2025, \aj, 169, 118

\bibitem[Snaith et~al.(2014)]{Snaith2014}
Snaith, O.~N., Haywood, M., Di~Matteo, P., Lehnert, M.~D., Combes, F., Katz, D., \& G{\'o}mez, A. 2014, \apjl, 781, L31

\bibitem[Snaith et~al.(2015)]{Snaith2015}
Snaith, O.~N., Haywood, M., Di~Matteo, P., Lehnert, M.~D., Combes, F., Katz, D., \& G{\'o}mez, A. 2015, \aap, 578, A87

\bibitem[Suresh et~al.(2023)]{Suresh2023}
Suresh, A., et~al. 2023, \aj, 165, 255

\bibitem[Tarter(2001)]{Tarter2001}
Tarter, J. 2001, \araa, 39, 511

\bibitem[Tarter(2007)]{Tarter2007}
Tarter, J.~C. 2007, in Highlights of Astronomy, 14, 14

\bibitem[Tremblay et~al.(2026)]{Tremblay2026}
Tremblay, C.~D., et~al. 2026, arXiv:2606.27565

\bibitem[Tsumura(2026)]{Tsumura2026Lifetime}
Tsumura, K. 2026, arXiv:2612.00593

\bibitem[Uno et~al.(2027)]{Uno2027MeerKATClusters}
Uno, Y., Czech, D., Tremblay, C.~D., Hashimoto, T., Chibueze, J.~O., Chiu, I.-N., Goto, T., \& Phan, T.~L. 2027, \aj, 173, 3

\bibitem[Vardi(1982)]{Vardi1982}
Vardi, Y. 1982, Ann. Stat., 10, 616

\bibitem[Virtanen et~al.(2020)]{Virtanen2020}
Virtanen, P., et~al. 2020, Nat. Methods, 17, 261

\bibitem[W{\l}odarczyk-Sroka et~al.(2020)]{WlodarczykSroka2020}
W{\l}odarczyk-Sroka, B.~S., Garrett, M.~A., \& Siemion, A. P.~V. 2020, \mnras, 498, 5720

\bibitem[Wright et~al.(2018)]{Wright2018}
Wright, J.~T., Kanodia, S., \& Lubar, E.~G. 2018, \aj, 156, 260

\bibitem[Wright et~al.(2022)]{Wright2022}
Wright, J.~T., Haqq-Misra, J., Frank, A., Kopparapu, R., Lingam, M., \& Sheikh, S.~Z. 2022, \apjl, 927, L30

\end{thebibliography}
\end{document}